\documentclass[oneside,11pt]{article}

\usepackage{arxivpaper}

\newcommand{\E}{\mathrm{E}}
\newcommand{\rd}{\mathrm{d}}
\newcommand{\im}{\mathrm{i}}
\newcommand{\Z}{\mathbb{Z}}
\DeclareMathOperator{\Real}{Re}
\DeclareMathOperator{\Imag}{Im}

\newcommand{\WTerrwr}{$1.9 \cdot 10^{-3}$}
\newcommand{\WTerrwrK}{$1.9 \cdot 10^{-4}$}
\newcommand{\WTerrwrthree}{$8.2 \cdot 10^{-8}$}
\newcommand{\WTevalwr}{64}
\newcommand{\WTevalwrK}{632}
\newcommand{\WTKstarone}{$9 \cdot 10^{14}$}
\newcommand{\WTKstarthree}{$7 \cdot 10^{4}$}
\newcommand{\WTmlewr}{213}
\newcommand{\WTmleprofwr}{4.4}
\newcommand{\WTfailwr}{52}
\newcommand{\WTunscoredwr}{56}
\newcommand{\WTmlefixlo}{8}
\newcommand{\WTmlefixhi}{86}
\newcommand{\WTmleagree}{0.4\pct{}}
\newcommand{\WTbiasscl}{0.7\pct{}}
\newcommand{\WTbiasswr}{3.0\pct{}}
\newcommand{\WTvmfactor}{3.6}
\newcommand{\WTvmceilLone}{$3.4 \cdot 10^{-3}$}
\newcommand{\WTvmprice}{1.6}
\newcommand{\WTvmsupFbetter}{71}
\newcommand{\WTvmsupF}{$3.7 \cdot 10^{-3}$}
\newcommand{\WTvmsupFrho}{0.48}
\newcommand{\WTwnLtwentyone}{$3.4 \cdot 10^{-2}$}
\newcommand{\WTwnLfivesigtwo}{$5.3 \cdot 10^{-3}$}
\newcommand{\WTwnKtwentyone}{$6.7 \cdot 10^{-3}$}
\newcommand{\WTsitesinterior}{9}
\newcommand{\WTsitesfive}{6}
\newcommand{\WTsiteswn}{4}
\newcommand{\WTgofmin}{0.055}
\newcommand{\defin}{:=}

\title{The wrapped Student's \texorpdfstring{$t$}{t} distribution with odd degrees of freedom}
\author{Eduardo Garc\'ia-Portugu\'es\aff{1,*} and Shogo Kato\aff{2}}
\affiliations{%
  \footnotetext[1]{Department of Statistics, Universidad Carlos III de Madrid (Spain).}%
  \footnotetext[2]{Institute of Statistical Mathematics (Japan).}%
  {\footnotetext{Corresponding author. e-mail: \href{mailto:edgarcia@est-econ.uc3m.es}{edgarcia@est-econ.uc3m.es}.}}%
}

\begin{document}

\ifmain

\maketitle

\begin{abstract}
  The wrapped Student's $t$ family of circular distributions bridges the wrapped Cauchy and wrapped normal distributions, but its density has hitherto been regarded as expressible only through an infinite summation. We show that, when the number of degrees of freedom is an odd integer, the density, the distribution function, and the trigonometric moments all admit elementary closed forms, obtained by summing the underlying Fourier series through derivatives of the Poisson kernel. The first and heaviest-tailed member of this class is the wrapped Cauchy distribution; the rest are rational trigonometric densities, lighter-tailed and equally tractable. Against the standard truncation of the wrapping sum, the closed forms are faster and more accurate, and they also yield series-free approximations to the von Mises and wrapped normal distribution functions. An analysis of the orientations of termite mounds at 14 sites shows the odd wrapped $t$ fits the data well and clusters the sites by their tail weight.
\end{abstract}
\printkeywords

\section{Introduction}
\label{sec:intro}

Circular data comprise observations measured as angles in $[0,2\pi)$ or, equivalently, as points on the unit circle $\mathbb{S}^1$, hence exhibiting periodicity. One canonical construction for circular distribution models is wrapping: a density $f$ on the real line is wound around the circle through the map $x\mapsto x \bmod 2\pi$, yielding the wrapped density $\theta \in [0, 2\pi) \mapsto \sum_{k \in \Z} f(\theta + 2\pi k)$ that inherits the location, scale, and symmetry of its linear parent, while its trigonometric moments are the values of the parent characteristic function at the integers (\citealp[p.~2]{Levy1939}; \citealp[Sec.~3.5.7]{Mardia1999a}). Three symmetric unimodal distributions dominate applied circular statistics, and their analytical properties differ sharply. The Wrapped Cauchy (WC) density is a rational trigonometric function whose distribution function and quantiles are explicit, and whose maximum likelihood estimates are computed by a simple fixed-point iteration \citep[Sec.~2]{Kent1988}. The Wrapped Normal (WN) density is an infinite series, evaluated by truncating one of two expansions, the wrapping sum and the Fourier series, related by the Jacobi theta-function transformation, and switching between them \citep[Sec.~III.C]{Kurz2014a}. The von Mises (vM) density is not a wrapped law but an exponential model; even so, its normalising constant is a Bessel function, and series or quadrature are required for its distribution function. A parameter controlling tail weight, the peakedness of the density about its mode relative to the mass near the antimode, is absent from all three models.

\citet{Pewsey2007} introduced the wrapped Student's $t$ family to add that tail parameter. Wrapping the location-scale Student's $t$ distribution with $\nu$ degrees of freedom gives the Wrapped $t$ (WT) family, symmetric and unimodal, which contains the heavy-tailed WC distribution at $\nu = 1$ and the light-tailed WN distribution as $\nu \to \infty$. The family is, however, more demanding computationally than either of its extremes: its density `can, in general, only be expressed in terms of an infinite summation' \citep[Sec.~2.2]{Pewsey2007}, a limitation inherited by downstream inference. Almost two decades later, the review of \citet[Sec.~2.37]{Bell2024} still reports neither a closed-form density nor a distribution function for the family. To our knowledge, the only implementations in R follow the same approach: \citet[Sec.~4.3.15]{Pewsey2013} advise truncating the wrapping sum, while the package \texttt{Wrapped} \citep[Eqs.~(3) and (4)]{Nadarajah2017}, archived on CRAN in 2020, truncates that sum at 100 windings by default. The truncation keeps non-negative summands but converges slowly for heavy-tailed parents (Section~\ref{sec:inference}).

This computational burden is a consequence of leaving $\nu$ unrestricted. We show that, for odd degrees of freedom, $\nu = 2m + 1$ with $m = 0, 1, 2, \ldots$, the density, the distribution function, and the trigonometric moments of the WT distribution are elementary closed-form expressions, free of both series and Bessel functions. The key is that, for these $\nu$, the modified Bessel function in the Student's $t$ characteristic function reduces to an elementary expression, so the Fourier coefficients of the wrapped law become a polynomial times a geometric sequence; the Fourier series is then summed exactly by differentiating the Poisson kernel with respect to its radius. The WC distribution then sits at the first \emph{rung} of a \emph{ladder}, the odd grid $\nu = 1, 3, 5, \ldots$, of increasingly light-tailed rational trigonometric densities that climbs towards the WN distribution. Every rung inherits fast and precise likelihood inference and a closed-form distribution function. We also show that the closed-form density lies in the linear span of the reciprocal powers of the Poisson kernel, connecting with the circular densities of \citet{Jones2005}, \citet{Shimizu2002}, and \citet{Kato2013}.

The rest of this paper is organised as follows. Section~\ref{sec:density} derives the density and its expansion in known circular densities, Section~\ref{sec:cdf} the distribution function and a goodness-of-fit test, and Section~\ref{sec:moments} the trigonometric moments, the shape of the family, and the identifiability of its three parameters. The closed forms are then used for likelihood inference, with an accuracy and speed comparison against the existing truncation approach (Section~\ref{sec:inference}), series-free approximations to the vM and WN distributions (Section~\ref{sec:vonmises}), and an analysis of termite mound orientations at 14 sites in northern Queensland (Section~\ref{sec:application}). Section~\ref{sec:discussion} concludes. Proofs are collected in Appendix~\ref{app:proofs}.

\section{The odd wrapped Student's \texorpdfstring{$t$}{t} distribution}
\label{sec:density}

\subsection{Definition and characteristic function}
\label{subsec:cf}

Let $T_\nu$ be a standard Student's $t$ random variable with $\nu > 0$ degrees of freedom, with density given by
\begin{align*}
  f_{T_\nu}(x) = \frac{\Gamma((\nu + 1) / 2)}{\sqrt{\nu \pi}\,
  \Gamma(\nu / 2)} \left(1 + \frac{x^2}{\nu}\right)^{-(\nu + 1)/2},
  \qquad x \in \mathbb{R}.
\end{align*}
Let $X \defin \mu + s T_\nu$, with location $\mu \in [0, 2\pi)$ and scale $s > 0$. Wrapping $X$ onto the unit circle produces the circular random variable $\Theta = X \bmod 2\pi$, whose density is
\begin{align}
  f_{\mathrm{WT}}(\theta; \mu, s, \nu) = \sum_{k \in \Z}
  f_X(\theta + 2\pi k), \qquad \theta \in [0, 2\pi),
  \label{eq:wrap}
\end{align}
where $f_X$ is the density of $X$. The distribution of $\Theta$ is the wrapped $t$ distribution $\mathrm{WT}(\mu, s, \nu)$ studied by \citet{Pewsey2007}, a symmetric unimodal family that contains the WC ($\nu = 1$) and the WN ($\nu \to \infty$) distributions as particular and limiting cases. Note that \eqref{eq:wrap} also holds for the alternative parametrisation $\theta, \mu \in [-\pi, \pi)$ common in the literature.

Throughout the paper, we use the following notation:
\begin{align}
  a \defin \sqrt{\nu} s, \qquad r \defin e^{-a}, \qquad u \defin \theta - \mu, \label{eq:notation}
\end{align}
so that $r \in (0, 1)$ since $a > 0$. With the above notation, the characteristic function of $X$ is
\begin{align}
  \varphi_X(t) = \E\left(e^{\im t X}\right)
  = e^{\im \mu t} \frac{(a |t|)^{\nu/2} K_{\nu/2}(a |t|)}
  {2^{\nu/2 - 1} \Gamma(\nu/2)}, \qquad t \neq 0,
  \label{eq:cf_bessel}
\end{align}
(\citealp[Eq.~(4.5)]{Hurst1995}; \citealp[Sec.~2]{Dreier2002}; \citealp[Eq.~(1.2)]{Gaunt2021}) and $\varphi_X(0) = 1$ by continuity, where $K_{\nu/2}$ denotes the modified Bessel function of the second kind and order $\nu/2$. For $\nu = 2m + 1$, $m\geq0$ an integer, the order in \eqref{eq:cf_bessel} is the half-integer $m + 1/2$, and the finite expansion \citep[Eqs.~10.47.9 and 10.49.12]{NIST:DLMF}
\begin{align}
  K_{m+1/2}(z) = \sqrt{\frac{\pi}{2z}}\, e^{-z} \sum_{i = 0}^m
  \frac{(m+i)!}{i!\,(m-i)!\,(2z)^i}
  \label{eq:bessel_half}
\end{align}
reduces the Bessel function to an elementary expression. Substituting \eqref{eq:bessel_half} with $z = a|t|$ into \eqref{eq:cf_bessel}, the prefactor $(a|t|)^{m+1/2}\sqrt{\pi/(2a|t|)} = \sqrt{\pi/2}\, (a|t|)^m$ combines with $\Gamma(m + 1/2) = \sqrt{\pi}\, (2m)!/(4^m m!)$ to give, after re-indexing by $j = m - i$,
\begin{align}
  \varphi_X(t) = e^{\im \mu t}\, e^{-a|t|}\, P_m(a|t|), \qquad \nu = 2m + 1,
  \label{eq:cf_odd}
\end{align}
where $P_m$ is the degree-$m$ polynomial
\begin{align}
  P_m(z) \defin \sum_{j=0}^m b_{m,j} z^j, \qquad
  b_{m,j} \defin \frac{2^j\, m!\, (2m-j)!}{(2m)!\, (m-j)!\, j!}, \qquad
  j = 0, \ldots, m.
  \label{eq:Pm}
\end{align}
Both \eqref{eq:cf_odd} and the coefficients in \eqref{eq:Pm} are due to \citet[Sec.~1]{Fisher1956}. The first few of these polynomials are
\begin{align*}
  P_0(z) = 1, \quad P_1(z) = 1 + z, \quad
  P_2(z) = 1 + z + \tfrac{1}{3}z^2, \quad
  P_3(z) = 1 + z + \tfrac{2}{5}z^2 + \tfrac{1}{15}z^3.
\end{align*}
Since $b_{m,0} = 1$ and $b_{m,j} > 0$, $P_m(z) > 0$ for $z \geq 0$.

\subsection{Closed form of the density}
\label{subsec:pdf}

The Fourier coefficients of $f_{\mathrm{WT}}$ are the values of $\varphi_X$ at the integers, and the inversion formula for circular distributions recovers the density from the characteristic function. Combined with \eqref{eq:cf_odd} and $e^{-a|k|} = r^{|k|}$,
\begin{align}
  f_{\mathrm{WT}}(\theta; \mu, s, \nu)
  &= \frac{1}{2\pi} \sum_{k \in \Z} \varphi_X(k) e^{-\im k \theta}
  = \frac{1}{2\pi} \sum_{k \in \Z} P_m(a|k|)\, r^{|k|} e^{-\im k u}\nonumber \\
  &= \frac{1}{2\pi} \sum_{j=0}^m b_{m,j}\, a^j
  \sum_{k \in \Z} |k|^j r^{|k|} e^{-\im k u},
  \label{eq:fourier}
\end{align}
where the second equality substitutes \eqref{eq:cf_odd} and absorbs $e^{\im k \mu}$ into $e^{-\im k u}$, and the third expands $P_m$ and exchanges the two absolutely convergent sums.

The inner sums in \eqref{eq:fourier} are generated by the Poisson kernel:
\begin{align}
  \mathcal{P}_r(u) \defin \frac{1 - r^2}{1 - 2r\cos u + r^2}
  = \sum_{k \in \Z} r^{|k|} e^{-\im k u}.
  \label{eq:poisson}
\end{align}
Let $\mathcal{L}_r \defin r\cdot \partial/\partial r$ be a differential operator acting on the $r$ variable. Since $\mathcal{L}_r r^{|k|} = |k| r^{|k|}$, applying $\mathcal{L}_r$ $j$ times to \eqref{eq:poisson} gives $\mathcal{L}_r^j \mathcal{P}_r(u) = \sum_{k \in \Z} |k|^j r^{|k|} e^{-\im k u}$, the inner sum in \eqref{eq:fourier}.

\begin{proposition}
\label{prop:pdf}
For $\nu = 2m + 1$, $m\geq0$ an integer,
\begin{align}
  f_{\mathrm{WT}}(\theta; \mu, s, \nu) = \frac{1}{2\pi} \sum_{j=0}^m
  b_{m,j}\, a^j\, \mathcal{L}_r^j \mathcal{P}_r(\theta - \mu), \qquad
  \theta \in [0, 2\pi),
  \label{eq:pdf_closed}
\end{align}
with $a = \sqrt{\nu} s$ and $r = e^{-a}$ as in \eqref{eq:notation}, and $b_{m,j}$ as in \eqref{eq:Pm}.
\end{proposition}

Writing $D(u) \defin 1 - 2r\cos u + r^2$, the first operator images are
\begin{equation}
\begin{aligned}
  \mathcal{L}_r \mathcal{P}_r(u) &= \frac{2r\{(1 + r^2)\cos u - 2r\}}{D(u)^2}, \\
  \mathcal{L}_r^2 \mathcal{P}_r(u)
  &= \frac{2r(1 - r^2)\{D(u)\cos u - 4r\sin^2 u\}}{D(u)^3}.
\end{aligned}
\label{eq:LP}
\end{equation}

\begin{remark}
\label{rem:eval}
For numerical work $D(u)$ is best evaluated as $(1 - r)^2 + 4r\sin^2(u/2)$, a sum of positive terms, with the factors $1 - r$ and $1 - r^2$ obtained from $e^{-a} - 1$ and $e^{-2a} - 1$ through a standard \texttt{expm1} routine. This returns $\mathcal{P}_r$ to a few machine epsilons $\epsilon$, whereas the naive form carries a relative error of order $\epsilon / (1 - r)^2$.
\end{remark}

The pattern of \eqref{eq:LP} is general: the operator images of the Poisson kernel and of its antiderivative $\mathcal{Q}_r(u) \defin \int_0^u \mathcal{P}_r(v)\, \rd v$, needed in Section~\ref{sec:cdf}, are generated by the Eulerian polynomials, defined through the generating identity $\sum_{k \geq 1} k^j z^k = z A_j(z) / (1 - z)^{j+1}$ \citep[Sec.~6.2]{Graham1994}, the first ones being $A_0(z) = A_1(z) = 1$, $A_2(z) = 1 + z$, and $A_3(z) = 1 + 4z + z^2$. Writing $A_j(z) = \sum_{k = 0}^{j-1} E_{j,k}\, z^k$ for $j \geq 1$, every $A_j$ has positive integer coefficients available exactly through the recurrence $E_{j,k} = (k + 1) E_{j-1,k} + (j - k) E_{j-1,k-1}$ \citep[Eq.~6.35]{Graham1994}, started at $E_{1,0} = 1$ with $E_{j,k} = 0$ for $k \notin \{0, \ldots, j - 1\}$.

\begin{proposition}
\label{prop:eulerian}
With $z \defin r e^{-\im u}$, $r \in (0, 1)$, $u \in \mathbb{R}$, and $A_j$ the $j$th Eulerian polynomial, for $j \geq 1$,
\begin{align}
  \mathcal{L}_r^j \mathcal{P}_r(u) = 2\,\Real\,\frac{z A_j(z)}{(1 - z)^{j+1}},
  \qquad
  \mathcal{L}_r^j \mathcal{Q}_r(u) = -2\,\Imag\,\frac{z A_{j-1}(z)}{(1 - z)^j},
  \label{eq:eulerian}
\end{align}
whereas for $j = 0$, $\mathcal{P}_r(u) = 1 + 2\,\Real\{z / (1 - z)\}$ and $\mathcal{Q}_r(u) = u + 2\,\Imag\log(1 - z)$.
\end{proposition}

\begin{corollary}
\label{cor:rational}
For $r \in (0, 1)$ and $j \geq 0$, $\mathcal{L}_r^j \mathcal{P}_r(u) = N_j(\cos u, r) / D(u)^{j+1}$ and, for $j \geq 1$, $\mathcal{L}_r^j \mathcal{Q}_r(u) = \sin u\, T_j(\cos u, r) / D(u)^j$, with $N_j$ and $T_j$ polynomials in $\cos u$ of degrees at most $j$ and $j - 1$, respectively, and coefficients depending on $r$. In particular, \eqref{eq:pdf_closed} is a rational trigonometric function of $\theta$.
\end{corollary}

\begin{example}[Density for $\nu = 1$, the wrapped Cauchy]
\label{ex:wc}
For $\nu = 1$ we have $P_0(z) = 1$, $a = s$, $r = e^{-s}$, and \eqref{eq:pdf_closed} reduces to
\begin{align*}
  f_\mathrm{WC}(\theta; \mu, r) = \frac{1}{2\pi}
  \frac{1 - r^2}{1 - 2r\cos(\theta - \mu) + r^2},
\end{align*}
the WC density with location $\mu$ and concentration $r = e^{-s}$ (the mean resultant length of Section~\ref{sec:moments}).
\end{example}

\begin{example}[Density for $\nu = 3$]
\label{ex:nu3}
For $\nu = 3$ we have $P_1(z) = 1 + z$, $a = \sqrt{3} s$, $r = e^{-\sqrt{3} s}$, and, with the first operator image in \eqref{eq:LP},
\begin{align*}
  f_{\mathrm{WT}}(\theta; \mu, s, 3) = \frac{1}{2\pi} \left[
  \frac{1 - r^2}{D(u)}
  + a\, \frac{2r\{(1 + r^2)\cos u - 2r\}}{D(u)^2} \right].
\end{align*}
\end{example}

\begin{example}[Density for $\nu = 5$]
\label{ex:nu5}
For $\nu = 5$ we have $P_2(z) = 1 + z + \tfrac13 z^2$, $a = \sqrt{5} s$, and
\begin{align*}
  f_{\mathrm{WT}}(\theta; \mu, s, 5) = \frac{1}{2\pi} \left\{ \mathcal{P}_r(u)
  + a \mathcal{L}_r \mathcal{P}_r(u) + \frac{a^2}{3} \mathcal{L}_r^2 \mathcal{P}_r(u) \right\},
\end{align*}
with both operator images given in \eqref{eq:LP}.
\end{example}

\begin{remark}
\label{rem:accuracy}
By \eqref{eq:fourier}, each $\mathcal{L}_r^j \mathcal{P}_r$ attains its maximum at $\theta = \mu$, so the magnitudes of the $m + 1$ terms of \eqref{eq:pdf_closed} sum to at most $2\pi f_{\mathrm{WT}}(\mu; \mu, s, \nu)$. Double precision hence returns \eqref{eq:pdf_closed} with an absolute error of order $\epsilon f_{\mathrm{WT}}(\mu; \mu, s, \nu)$ uniformly in $\theta$, so cancellation ruins the relative accuracy far from the mode, yet the normalised density $f_{\mathrm{WT}}(\theta; \mu, s, \nu) / f_{\mathrm{WT}}(\mu; \mu, s, \nu)$ keeps an absolute error of order $\epsilon$ at every~$\theta$.
\end{remark}

\subsection{Connection to existing circular families}
\label{subsec:connection}

The closed form \eqref{eq:pdf_closed} places the odd-$\nu$ wrapped $t$ in the linear span of the densities proportional to $D(u)^{-k}$, $k = 1, \ldots, m + 1$, which are themselves known circular models: the family of \citet[Eq.~(1)]{Jones2005} with power parameter $\psi = -1/k$, the Pearson type VII distributions on the circle of \citet[Sec.~3]{Shimizu2002} (densities in $\cos(\theta - \mu)$, not wrapped laws), and, for $k = 2$, the equal-concentration, equal-location submodel of \citet[Sec.~2.4, Case 2]{Kato2013}. Corollary~\ref{cor:expansion} turns this observation into an explicit expansion with computable weights, of which the first one admits a closed form.

\begin{corollary}
\label{cor:expansion}
For $\nu = 2m + 1$, $m\geq0$ an integer,
\begin{align}
  f_{\mathrm{WT}}(\theta; \mu, s, \nu) = \sum_{k=1}^{m+1} w_k\, g_k(\theta),
  \label{eq:expansion}
\end{align}
where $g_k(\theta) = D(u)^{-k} / c_k$ is the density of \citet{Jones2005} with power parameter $\psi = -1/k$, whose normalising constant is
\begin{align}
  c_k = 2\pi (1 - r^2)^{1 - 2k} \sum_{i=0}^{k-1} \binom{k-1}{i}^2 r^{2i}.
  \label{eq:cn}
\end{align}
The weights satisfy $\sum_{k=1}^{m+1} w_k = 1$ and
\begin{align}
  w_1 = \frac{P_m(-a) - e^{-2a} P_m(a)}{1 - e^{-2a}}
  = (-1)^m\, \frac{b_{m,m}\, a^{m+1} e^{-a} \sqrt{2\pi/a}\,
  I_{m+1/2}(a)}{1 - e^{-2a}},
  \label{eq:w1}
\end{align}
where $I_{m+1/2}$ is the modified Bessel function of the first kind and order $m + 1/2$. In particular, $\mathrm{sign}(w_1) = (-1)^m$.
\end{corollary}

For $\nu = 3$ the corollary reads
\begin{align}
  f_{\mathrm{WT}}(\theta; \mu, s, 3) = w_1\, f_{\mathrm{WC}}(\theta; \mu, r)
  + w_2\, g_2(\theta), \quad
  w_2 = \frac{a(1 + r^2)}{1 - r^2}, \quad w_1 = 1 - w_2,
  \label{eq:signed}
\end{align}
where $g_1 = f_{\mathrm{WC}}(\cdot\,; \mu, r)$ is the WC density of Example~\ref{ex:wc}, $g_2(\theta) = (1 - r^2)^3 / \{2\pi (1 + r^2) D(u)^2\}$ is the \citet{Kato2013} density, and the expression for $w_1$ is \eqref{eq:w1} at $m = 1$. Since $w_1 < 0$ by \eqref{eq:w1} and $w_1 + w_2 = 1$, the weight $w_2$ exceeds one and the combination \eqref{eq:signed} is signed. The constant \eqref{eq:cn} specialises the associated Legendre function normalising constant of \citet[Sec.~2.2]{Jones2005}, which collapses to a Legendre polynomial when the degree $1/\psi = -k$ is a negative integer. Moreover, \citet[Case 5]{Jones2005} obtained the linear Student's $t$ distribution with $2m + 1$ degrees of freedom as a degenerate large-concentration limit of their $\psi = -1/(m+1)$ member, whereas \eqref{eq:expansion} is an exact identity at every concentration and concerns the wrapped law.

Table~\ref{tab:weights} lists the weights for the first rungs beyond the WC, at matched mean resultant lengths $\rho$ (Section~\ref{sec:moments}). They alternate in sign, with the weight $w_{m+1}$ positive, and grow in magnitude as the concentration decreases; the expansion \eqref{eq:expansion} is thus signed rather than convex at every rung of the table, and at every odd $m$ since $w_1 < 0$ there, and the WT distribution is not a mixture of the densities $g_k$. Note \eqref{eq:expansion} is not an explicit computational formula for $f_{\mathrm{WT}}$, unlike \eqref{eq:pdf_closed}.

\begin{table}[!ht]
\caption{Weights $w_k$ of the Poisson-kernel-power expansion of Corollary~\ref{cor:expansion}, for the first rungs of the odd grid beyond the WC, at two population mean resultant lengths $\rho$.}
\label{tab:weights}
\centering
\small
\begin{tabular}{rrrrrrrr}
\toprule
$\rho$ & $\nu$ & $w_1$ & $w_2$ & $w_3$ & $w_4$ & $w_5$ & $\sum_k w_k$ \\
\midrule
0.5 & 3 & $-0.7996$ & $1.7996$ & --- & --- & --- & $1.0000$ \\
    & 5 & $0.4353$ & $-3.2648$ & $3.8295$ & --- & --- & $1.0000$ \\
    & 7 & $-0.1736$ & $3.9267$ & $-12.3848$ & $9.6318$ & --- & $1.0000$ \\
    & 9 & $0.0549$ & $-3.6795$ & $24.7518$ & $-47.7478$ & $27.6206$ & $1.0000$ \\
0.8 & 3 & $-0.2169$ & $1.2169$ & --- & --- & --- & $1.0000$ \\
    & 5 & $0.0441$ & $-0.6674$ & $1.6233$ & --- & --- & $1.0000$ \\
    & 7 & $-0.0067$ & $0.2984$ & $-1.7032$ & $2.4115$ & --- & $1.0000$ \\
    & 9 & $0.0008$ & $-0.1103$ & $1.2833$ & $-4.1185$ & $3.9448$ & $1.0000$ \\
\bottomrule
\end{tabular}
\end{table}

\section{Distribution function and goodness of fit}
\label{sec:cdf}

We now compute the distribution function $F_{\mathrm{WT}}(\theta; \mu, s, \nu) \defin \int_0^\theta f_{\mathrm{WT}}(\vartheta; \mu, s, \nu)\, \rd \vartheta$, $\theta \in [0, 2\pi)$. Recall from Section~\ref{subsec:pdf} the antiderivative $\mathcal{Q}_r$ of the Poisson kernel. Integrating the Fourier series $\mathcal{P}_r(u) = 1 + 2\sum_{k=1}^\infty r^k \cos(ku)$ term by term, and summing it as in Proposition~\ref{prop:eulerian}, gives
\begin{align}
  \mathcal{Q}_r(u) = u + 2 \sum_{k=1}^\infty \frac{r^k}{k} \sin(ku)
  = u + 2\arctan\left( \frac{r \sin u}{1 - r\cos u} \right),
  \label{eq:antider}
\end{align}
which is continuous in $u$, satisfies $\mathcal{Q}_r(0) = 0$, and obeys the winding identity $\mathcal{Q}_r(u + 2\pi) = \mathcal{Q}_r(u) + 2\pi$. Since $\partial_u \mathcal{Q}_r = \mathcal{P}_r$ and $\mathcal{L}_r$ acts only on $r$, we have $\partial_u \{\mathcal{L}_r^j \mathcal{Q}_r\} = \mathcal{L}_r^j \mathcal{P}_r$, and integrating \eqref{eq:pdf_closed} termwise yields the following result.

\begin{proposition}
\label{prop:cdf}
For $\nu = 2m + 1$, $m\geq0$ an integer,
\begin{align}
  F_{\mathrm{WT}}(\theta; \mu, s, \nu) = \frac{1}{2\pi} \sum_{j=0}^m
  b_{m,j}\, a^j
  \left\{ \mathcal{L}_r^j \mathcal{Q}_r(\theta - \mu) - \mathcal{L}_r^j \mathcal{Q}_r(-\mu)
  \right\}, \quad \theta \in [0, 2\pi).
  \label{eq:cdf_closed}
\end{align}
\end{proposition}

The first operator images of $\mathcal{Q}_r$ are
\begin{align}
  \mathcal{L}_r \mathcal{Q}_r(u) = \frac{2r\sin u}{D(u)}, \qquad
  \mathcal{L}_r^2 \mathcal{Q}_r(u) = \frac{2r(1 - r^2)\sin u}{D(u)^2}.
  \label{eq:LA}
\end{align}

\begin{example}[Distribution function for $\nu = 3$]
\label{ex:cdf3}
For $\nu = 3$,
\begin{align*}
  F_{\mathrm{WT}}(\theta; \mu, s, 3) = \frac{1}{2\pi} \left[
  \mathcal{Q}_r(\theta - \mu)
  - \mathcal{Q}_r(-\mu) + a\left\{ \frac{2r\sin(\theta - \mu)}
  {D(\theta - \mu)} - \frac{2r\sin(-\mu)}{D(-\mu)} \right\} \right].
\end{align*}
\end{example}

\begin{example}[Distribution function for $\nu = 5$]
\label{ex:cdf5}
For $\nu = 5$, with both operator images in \eqref{eq:LA} and writing $\mathcal{G}_r(u) \defin \mathcal{Q}_r(u) + a \mathcal{L}_r \mathcal{Q}_r(u) + \tfrac{a^2}{3} \mathcal{L}_r^2 \mathcal{Q}_r(u)$,
\begin{align*}
  F_{\mathrm{WT}}(\theta; \mu, s, 5) = \frac{1}{2\pi}
  \left\{\mathcal{G}_r(\theta - \mu) - \mathcal{G}_r(-\mu)\right\}.
\end{align*}
\end{example}

Quantiles follow by monotone inversion: $F_{\mathrm{WT}}$ is continuous and strictly increasing, so $\theta_\alpha = F_{\mathrm{WT}}^{-1}(\alpha; \mu, s, \nu)$ is, for $\alpha \in (0, 1)$, the unique root of $F_{\mathrm{WT}}(\theta; \mu, s, \nu) - \alpha$ in $(0, 2\pi)$, and R's \texttt{uniroot} for an accuracy of order $10^{-12}$ needs about a dozen iterations, each costing one evaluation of \eqref{eq:cdf_closed}.

The closed-form distribution function enables a simple bootstrap-based goodness-of-fit test for $\mathrm{WT}(\mu, s, \nu)$. Since $2\pi F_{\mathrm{WT}}(\Theta; \mu, s, \nu) \sim \mathrm{Unif}(0, 2\pi)$ for $\Theta \sim \mathrm{WT}(\mu, s, \nu)$, the fit to a sample $\theta_1, \ldots, \theta_n$ is assessed through the circular uniformity of the transformed values $\{2\pi F_{\mathrm{WT}}(\theta_i; \hat{\mu}, \hat{s}, \nu)\}_{i=1}^n$. We measure this uniformity through the Projected Anderson--Darling (PAD) statistic $A_n$ of \citet{Garcia-Portugues2023}, as implemented in the \texttt{sphunif} package \citep{sphunif}. Its null distribution is affected by parameter estimation, so we calibrate it by parametric bootstrap at the fixed $\nu$: each of the $B$ replicates simulates $\theta_1^*, \ldots, \theta_n^* \sim \mathrm{WT}(\hat{\mu}, \hat{s}, \nu)$, fits $(\hat{\mu}^*, \hat{s}^*)$ by maximum likelihood, and recomputes the statistic on $\{2\pi F_{\mathrm{WT}}(\theta_i^*; \hat{\mu}^*, \hat{s}^*, \nu)\}_{i=1}^n$; the $p$-value is $(B + 1)^{-1}\sum_{b=1}^{B} 1_{\{A_n^{*b} \geq A_n\}}$. Simulation of $\Theta^*\sim \mathrm{WT}(\hat{\mu}, \hat{s}, \nu)$ is trivial by wrapping: $\Theta^* = (\hat{\mu} + \hat{s} T_\nu) \bmod 2\pi$.

\section{Trigonometric moments and shape}
\label{sec:moments}

The values of \eqref{eq:cf_odd} at the integers are precisely the trigonometric moments of $\Theta$:
\begin{align}
  \E\left(e^{\im p \Theta}\right) = \varphi_X(p)
  = e^{\im p \mu}\, r^{|p|}\, P_m(a|p|), \qquad p \in \Z.
  \label{eq:trig}
\end{align}
\citet[Sec.~4]{Kato2004} obtained finite expressions for these moments through the residue theorem; \eqref{eq:trig} recasts them without Bessel functions. Symmetry of $\Theta$ about the mean direction $\mu$ follows, as the moments \eqref{eq:trig} are positive multiples of $e^{\im p \mu}$. Setting $\rho_p \defin |\varphi_X(p)| = e^{-ap} P_m(ap)$ for $p \geq 1$, the mean resultant length $\rho\defin |\E(e^{\im\Theta})|$ of $\Theta$ becomes
\begin{align}
  \rho = e^{-a} P_m(a).
  \label{eq:mrl}
\end{align}
In particular, $\rho = e^{-s}$ for $\nu = 1$ and $\rho = e^{-\sqrt{3} s} (1 + \sqrt{3} s)$ for $\nu = 3$.

The WT distribution admits a scale-mixture representation. Writing $T_\nu = Z / \sqrt{W / \nu}$, with $Z\sim\mathcal{N}(0,1)$ and $W\sim\chi^2_\nu$ independent of $Z$, and conditioning on $W$, the variable $\Theta = (\mu + s T_\nu) \bmod 2\pi$ is the wrapping of a $\mathcal{N}(\mu, s^2 \nu / W)$ variable; integrating over the distribution of $W$ then expresses $f_{\mathrm{WT}}$ as a mixture of WN densities, an instance of the general mixture construction of wrapped families of \citet[Prop.~2.1]{Jammalamadaka2017}. Every WN density is symmetric about $\mu$ and strictly decreasing on $(\mu, \mu + \pi)$ \citep[Sec.~3.5.7]{Mardia1999a}; both properties are preserved under the mixing, and therefore $f_{\mathrm{WT}}$ is unimodal with mode $\mu$ and antimode $\mu + \pi$.

The mean resultant length \eqref{eq:mrl} is a strictly decreasing reparametrisation of the scale: $\rho$ determines $a$, and hence $s = a / \sqrt{\nu}$, for each fixed $m$, as the following lemma shows.

\begin{lemma}
\label{lem:rho}
For each $m \geq 0$, the function $a \mapsto e^{-a} P_m(a)$ is strictly decreasing on $[0, \infty)$, from $1$ at $a = 0$ to $0$ as $a \to \infty$.
\end{lemma}

\begin{remark}
\label{rem:fixedpoint}
Given $\rho \in (0, 1)$, the unique $a > 0$ with $e^{-a} P_m(a) = \rho$ is the limit of the fixed-point iteration $a \leftarrow \log\{P_m(a) / \rho\}$ from any starting value $a \geq 0$, the convergence being monotone because $0 \leq P_m' / P_m < 1$ on $(0, \infty)$ by the positivity of the coefficients \eqref{eq:Pm} and the proof of Lemma~\ref{lem:rho}.
\end{remark}

The circular variance $1 - \rho$ and the circular kurtosis of $\Theta$ are also elementary. \citet[Sec.~3.4]{Mardia1999a} define the latter as $\gamma_{\mathrm{MJ}}\defin\{\rho_2 \cos(\mu_2 - 2\mu) - \rho^4\} / (1 - \rho)^2$, with $\mu_2$ the direction of the second trigonometric moment. Because of symmetry, $\mu_2 = 2\mu$, and
\begin{align*}
  \gamma_{\mathrm{MJ}} = \frac{\rho_2 - \rho^4}{(1 - \rho)^2}, \qquad
  \rho_2 = e^{-2a} P_m(2a).
\end{align*}
For $\nu = 1$ the kurtosis is $\gamma_{\mathrm{MJ}} = \rho^2 (1 + \rho) / (1 - \rho)$. For $\nu = 3$, the kurtosis also depends on~$s$:
\begin{align*}
  \gamma_{\mathrm{MJ}} = \frac{\rho^2}{(1 - \rho)^2}
  \left\{\frac{1 + 2 \sqrt{3} s}{(1 + \sqrt{3} s)^2} - \rho^2\right\},
  \qquad \rho = e^{-\sqrt{3} s} (1 + \sqrt{3} s).
\end{align*}
In the WN limit $\rho_p = \rho^{p^2}$ \citep[Sec.~3.5.7]{Mardia1999a}, whence $\gamma_{\mathrm{MJ}} = 0$. Numerically, at fixed $\rho$ the kurtosis decreases strictly in $m$ towards the WN value, so the odd grid orders the family by peakedness and tail weight (Figure~\ref{fig:shapes}).

\citet[Sec.~2.6]{Batschelet1981} instead defines the circular kurtosis as $\gamma_{\mathrm{B}} \defin \rho_2 \cos(\mu_2 - 2\mu)$, which by symmetry reduces to $\gamma_{\mathrm{B}} = \rho_2$. Since $\gamma_{\mathrm{B}} = \rho^4 + (1 - \rho)^2 \gamma_{\mathrm{MJ}}$, for any fixed $\rho$ the measure $\gamma_{\mathrm{B}}$ shares the numerically observed monotonic decrease of $\gamma_{\mathrm{MJ}}$ with $m$ towards its WN limit $\rho^4$. In contrast, $\gamma_{\mathrm{B}}$ increases monotonically with $m$ for fixed $a$, since the coefficients $b_{m,j}$ in \eqref{eq:Pm} are non-decreasing in $m$.

\begin{figure}
\centering
\includegraphics[width=0.333\textwidth]{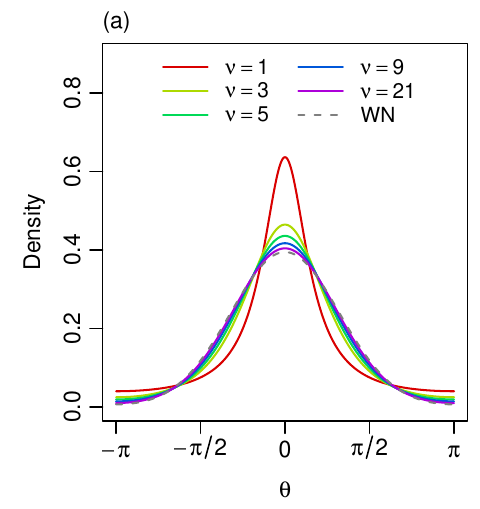}%
\includegraphics[width=0.333\textwidth]{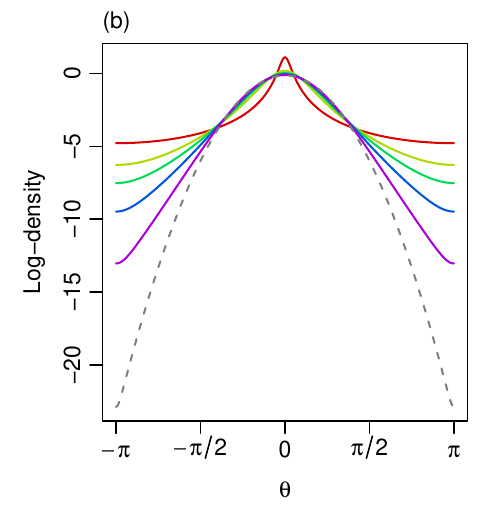}%
\includegraphics[width=0.333\textwidth]{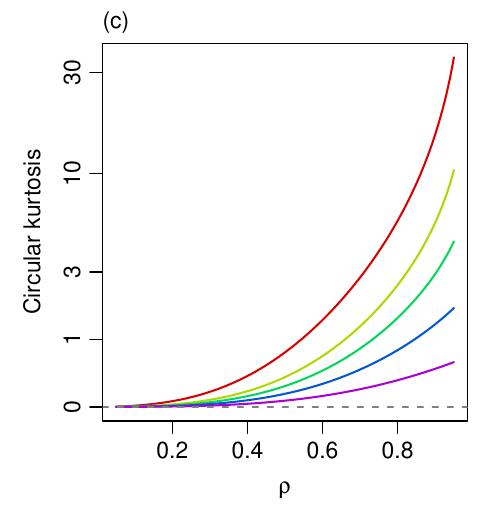}
\caption{Shapes along the odd grid, matched through the mean resultant length $\rho$ and centred at $\mu = 0$. (a) Densities for $\rho = 0.6$ and $\nu = 1, 3, 5, 9, 21$, together with the WN density. (b) Log-densities of the same six models at $\rho = 0.9$, showing the tail ordering near the antimode $\theta = \pm\pi$. (c) Circular kurtosis $\gamma_{\mathrm{MJ}}$ against $\rho$ for $\nu = 1, 3, 5, 9, 21$, on a $\log(1 + \gamma_{\mathrm{MJ}})$ ordinate, decreasing in $\nu$ towards the WN limit $\gamma_{\mathrm{MJ}} = 0$.}
\label{fig:shapes}
\end{figure}

Inference on $(\mu, s, \nu)$ presupposes identifiability, which holds for the whole family, not only the odd grid: distinct parameter triples yield distinct WT distributions, since the trigonometric moments, the values of \eqref{eq:cf_bessel} at the integers, recover $\mu$, and the decay of $\rho_p = |\varphi_X(p)|$ as $p \to \infty$ identifies first $a$ and then $\nu$, hence $s = a / \sqrt{\nu}$. Model selection over the odd grid, addressed in Section~\ref{sec:inference}, is therefore~well-posed.

\begin{remark}
\label{rem:idiv}
The Student's $t$ distribution is infinitely divisible for every $\nu > 0$ \citep{Grosswald1976a}, a result first established for odd $\nu$ by \citet{Grosswald1976}. Wrapping sends convolutions on the line to circular convolutions, so $\mathrm{WT}(\mu, s, \nu)$ inherits infinite divisibility. Wrapping the L\'evy process whose value at unit time follows the $\mu + s T_\nu$ distribution generates a L\'evy process on $[0, 2\pi)$ whose law at unit time is $\mathrm{WT}(\mu, s, \nu)$. This wrapped process is Markovian and ergodic, with circular uniform stationary law, but, since the Student's $t$ distribution is not stable for $\nu \neq 1$, its increments over other spans are not in general WT. Ergodic processes with stationary law $\mathrm{WT}(\mu, s, \nu)$ are outlined in Section~\ref{sec:discussion}.
\end{remark}

\section{Likelihood inference}
\label{sec:inference}

\subsection{Maximum likelihood on the odd grid}
\label{subsec:mle}

Let $\theta_1, \ldots, \theta_n\sim\mathrm{WT}(\mu, s, \nu)$ be an i.i.d.\ sample with odd $\nu = 2m + 1$. Proposition~\ref{prop:pdf} turns the log-likelihood into the finite expression
\begin{align}
  \ell(\mu, s; m) = -n \log(2\pi) + \sum_{i=1}^n \log \left\{
  \sum_{j=0}^m b_{m,j}\, a^j\, \mathcal{L}_r^j \mathcal{P}_r(\theta_i - \mu)
  \right\}.
  \label{eq:loglik}
\end{align}
The log-likelihood \eqref{eq:loglik} is exact, smooth in $(\mu, s) \in \mathbb{R}\times(0, \infty)$, and evaluated in $O(nm^2)$ elementary operations via the Eulerian polynomials.

For fixed $m$, the maximum likelihood estimator $(\hat{\mu}, \hat{s})$ maximises \eqref{eq:loglik} over $[0, 2\pi) \times (0, \infty)$. We compute it by quasi-Newton optimisation in the unconstrained parametrisation $(\mu, \log s)$, running the BFGS method of R's \texttt{optim} function, restarted with Nelder--Mead should it not converge. Moment estimates supply starting values: the sample mean direction estimates $\mu$ and, by Lemma~\ref{lem:rho}, the unique $\hat{a}_0 > 0$ with $e^{-\hat{a}_0} P_m(\hat{a}_0) = \bar{R}$ (see Remark~\ref{rem:fixedpoint}), $\bar{R}\defin |\tfrac{1}{n}\sum_{i=1}^n e^{\im\theta_i}|$ the sample mean resultant length, gives $\hat{s}_0 = \hat{a}_0 / \sqrt{\nu}$.

\begin{proposition}[Score functions]
\label{prop:score}
For $\nu = 2m + 1$, $m\geq0$ an integer, the log-density of $\mathrm{WT}(\mu, s, \nu)$ has partial derivatives
\begin{align}
  \frac{\partial \log f_{\mathrm{WT}}(\theta; \mu, s, \nu)}{\partial \mu}
  &= -\frac{\partial \log f_{\mathrm{WT}}(\theta; \mu, s,
  \nu)}{\partial \theta}
  = \frac{\sum_{j=0}^m b_{m,j}\, a^j\,
  \mathcal{L}_r^{j+2} \mathcal{Q}_r(u)}{\sum_{j=0}^m b_{m,j}\, a^j\,
  \mathcal{L}_r^{j} \mathcal{P}_r(u)}, \nonumber \\
  \frac{\partial \log f_{\mathrm{WT}}(\theta; \mu, s, \nu)}{\partial \log s}
  &= \frac{\sum_{j=0}^m b_{m,j}\, a^j \left\{j\, \mathcal{L}_r^{j}
  \mathcal{P}_r(u) - a\, \mathcal{L}_r^{j+1} \mathcal{P}_r(u)\right\}}
  {\sum_{j=0}^m b_{m,j}\, a^j\, \mathcal{L}_r^{j} \mathcal{P}_r(u)},
  \label{eq:score}
\end{align}
with $u = \theta - \mu$ as in \eqref{eq:notation}.
\end{proposition}

The three scores are thus rational trigonometric functions, evaluated by the same operator images as the density and the distribution function, at orders raised by at most two.

\begin{corollary}
\label{cor:fisher}
Let $\boldsymbol{U}(\theta)$ collect the $(\mu, \log s)$ scores in \eqref{eq:score}. The Fisher information matrix $\boldsymbol{\mathcal{I}}(s) \defin \E\{\boldsymbol{U}(\Theta)\boldsymbol{U}(\Theta)^\top\}$ is diagonal and free of $\mu$.
\end{corollary}

From a sample, the information is estimated by the empirical information $\hat{\boldsymbol{\mathcal{I}}}(\hat{s}) \defin n^{-1}\sum_{i=1}^n \boldsymbol{U}(\theta_i)\boldsymbol{U}(\theta_i)^\top$, with the scores evaluated at the fit $(\hat{\mu}, \hat{s})$. The square root of the diagonal of $\{n\hat{\boldsymbol{\mathcal{I}}}(\hat{s})\}^{-1}$ gives the estimated standard errors of $(\hat{\mu}, \log \hat{s})$. The $100(1-\alpha)\pct$ Wald confidence intervals for $(\mu, s)$ are
\begin{align}
  \hat{\mu} \pm z_{\alpha/2}\, \widehat{\mathrm{se}}(\hat{\mu})\quad\text{and}\quad\hat{s}\, \exp\{\pm z_{\alpha/2}\, \widehat{\mathrm{se}}(\log \hat{s})\},
  \label{eq:ci_s}
\end{align}
the second guaranteeing positivity, with $z_{\alpha/2}$ the upper $\alpha/2$-quantile of the $\mathcal{N}(0,1)$. Since $\rho = e^{-a} P_m(a)$ is strictly decreasing in $s$ (Lemma~\ref{lem:rho}), \eqref{eq:ci_s} maps onto an interval for $\rho$ with the same coverage. The closed-form scores \eqref{eq:score} are used throughout, so no numerical differentiation enters the optimisation or the standard errors.

Since $\nu$ moves on the grid $\nu = 1, 3, 5, \ldots$, we base inference on $\nu$ on the profile log-likelihood. Write $\hat{\ell}(m)$ for the maximum of \eqref{eq:loglik} at rung $m$, let $\hat{m}\defin \arg\max_{m\geq0} \hat{\ell}(m)$, and set $\hat{\nu} = 2 \hat{m} + 1$. Besides $\hat{\nu}$, we report two summaries. The first is the profile set
\begin{align*}
  \mathcal{V} \defin \left\{ \nu = 2m + 1 :\, \hat{\ell}(m) \geq
  \hat{\ell}(\hat{m}) - 2 \right\},
\end{align*}
made of the rungs lying within two log-likelihood units of the best one. The two-unit cutoff is the usual profile-likelihood one: for a regular continuous parameter, $\{2m+1 : 2(\hat{\ell}(\hat m) - \hat{\ell}(m)) \leq \chi^2_{1; 0.95}\}$ is an asymptotic 95\pct{} confidence interval \citep[e.g.,][Sec.~2.6]{Pawitan2026}, and $\chi^2_{1; 0.95} / 2 \approx 1.92$ is rounded to two. We report $\mathcal{V}$ through the range of its elements; the upper end is $\infty$ when the last rung searched or the limiting WN fit still lies within two units of the maximum. The second is the Akaike Information Criterion (AIC), computed with three parameters for the $\mathrm{WT}(\mu, s, \nu)$ distribution and two for the WC, WN, and vM distributions.

If a wide range of values of $m$ is considered in practice, one could first obtain preliminary estimates of $(m, s)$ by treating $m$ as a continuous parameter and matching the absolute values of the first and second trigonometric moments, computed from \eqref{eq:cf_bessel}, to their sample counterparts. The preliminary estimate of $m$ could then be used to guide the profile-likelihood search, starting with integer values of $m$ in its neighbourhood.

\subsection{Simulation study}
\label{subsec:sim}

We generated $M = 1{,}000$ samples for each combination of sample size $n \in \{50, 500\}$, mean resultant length $\rho \in \{0.5, 0.8\}$, and degrees of freedom $\nu \in \{1, 3, 5, 9, \infty\}$, with location $\mu = \pi$ and scale matched to $\rho$ through Lemma~\ref{lem:rho}, or through $\rho = e^{-\sigma^2 / 2}$ at the WN end. Every sample was fitted on the grid $m = 0, \ldots, 10,\infty$, which yields $\hat{\nu}$ and the fitted density $\mathrm{WT}(\hat{\mu}, \hat{s}, \hat{\nu})$, the WN fit at the $\hat{\nu} = \infty$ end.

Table~\ref{tab:sim} reports the results. Bias and standard deviation refer to $\hat{\mu}$ and to the mean resultant length $\hat{\rho}$ of the selected fit; the coverages are those of the nominal 95\pct{} Wald intervals \eqref{eq:ci_s} at the data-generating rung, hence undefined at $\nu = \infty$; and the last column is the mean $L^1$ distance $\|f - \hat{f}\|_1 \defin \int_0^{2\pi} |f(\theta) - \hat{f}(\theta)|\, \rd \theta$, twice the total variation distance between the data-generating density $\mathrm{WT}(\mu, s, \nu)$ and the selected $\mathrm{WT}(\hat{\mu}, \hat{s}, \hat{\nu})$.

Both $\mu$ and $\rho$ are estimated with bias well below their standard deviation, and with near-nominal coverage wherever it is defined. The proportion of exact rung recovery decays as one climbs the ladder, from 0.97 at $\nu = 1$ to 0.11 at $\nu = 9$ when $n = 500$ and $\rho = 0.5$, because consecutive rungs grow increasingly alike; yet the profile set contains $\nu$ in at least 0.94 of the samples of every cell, and the $L^1$ error of the selected density varies little across rungs. Resolving the ladder rung by rung is thus hard, whereas bracketing it is easy, and the profile set $\mathcal{V}$ summarises the uncertainty on $\nu$ better than the point estimate $\hat{\nu}$. Both the recovery of $\nu$ and the $L^1$ errors improve with $n$, as expected.

\begin{table}[!ht]
\caption{Estimation and model selection on the odd grid, over $M = 1{,}000$ samples per combination of $(n,\rho,\nu)$: bias and standard deviation (both $\times 10^2$) and empirical 95\pct{} Wald coverages for $\mu$ and $\rho$; proportions of $\hat{\nu} = \nu$ and of $\nu \in \mathcal{V}$; and mean $L^1$ distance between the densities of $\mathrm{WT}(\mu, s, \nu)$ and $\mathrm{WT}(\hat{\mu}, \hat{s}, \hat{\nu})$.}
\label{tab:sim}
\centering
\small
\setlength{\tabcolsep}{4pt}
\begin{tabular}{rrrrrrrrrrrr}
\toprule
& & & \multicolumn{3}{c}{$\hat{\mu}$} & \multicolumn{3}{c}{$\hat{\rho}$}
& \multicolumn{2}{c}{Proportion} & \\
\cmidrule(lr){4-6} \cmidrule(lr){7-9} \cmidrule(lr){10-11}
\multicolumn{1}{c}{$n$} & \multicolumn{1}{c}{$\rho$}
& \multicolumn{1}{c}{$\nu$} & \multicolumn{1}{c}{Bias}
& \multicolumn{1}{c}{SD} & \multicolumn{1}{c}{Cover}
& \multicolumn{1}{c}{Bias} & \multicolumn{1}{c}{SD}
& \multicolumn{1}{c}{Cover} & \multicolumn{1}{c}{$\hat{\nu} = \nu$}
& \multicolumn{1}{c}{$\nu \in \mathcal{V}$}
& \multicolumn{1}{c}{$L^1$} \\
\midrule
50 & 0.5 & 1 & 0.61 & 15.91 & 0.95 & 2.14 & 7.97 & 0.95 & 0.71 & 0.97 & 0.181 \\
 &  & 3 & 1.10 & 19.37 & 0.94 & 1.43 & 7.60 & 0.96 & 0.24 & 0.96 & 0.178 \\
 &  & 5 & 0.12 & 20.06 & 0.94 & 1.20 & 7.68 & 0.96 & 0.10 & 0.98 & 0.174 \\
 &  & 9 & $-0.93$ & 20.47 & 0.93 & 1.26 & 7.67 & 0.94 & 0.03 & 0.99 & 0.172 \\
 &  & $\infty$ & $-0.14$ & 18.79 & --- & 1.93 & 7.06 & --- & 0.61 & 0.98 & 0.158 \\
 & 0.8 & 1 & 0.18 & 4.74 & 0.94 & 1.14 & 4.76 & 0.94 & 0.89 & 0.97 & 0.178 \\
 &  & 3 & 0.17 & 8.61 & 0.94 & 0.27 & 5.24 & 0.95 & 0.45 & 0.94 & 0.185 \\
 &  & 5 & $-0.35$ & 9.40 & 0.94 & 0.21 & 4.44 & 0.95 & 0.19 & 0.98 & 0.168 \\
 &  & 9 & $-0.03$ & 9.44 & 0.95 & 0.48 & 3.89 & 0.95 & 0.07 & 0.98 & 0.155 \\
 &  & $\infty$ & $-0.06$ & 9.50 & --- & 0.65 & 3.56 & --- & 0.72 & 0.98 & 0.143 \\
500 & 0.5 & 1 & $-0.11$ & 4.68 & 0.95 & 0.15 & 2.47 & 0.95 & 0.97 & 0.99 & 0.053 \\
 &  & 3 & $-0.06$ & 5.92 & 0.94 & 0.17 & 2.66 & 0.94 & 0.65 & 0.97 & 0.058 \\
 &  & 5 & $-0.09$ & 5.86 & 0.96 & 0.10 & 2.48 & 0.95 & 0.33 & 0.96 & 0.056 \\
 &  & 9 & 0.14 & 5.76 & 0.96 & $-0.14$ & 2.43 & 0.95 & 0.11 & 0.96 & 0.053 \\
 &  & $\infty$ & 0.04 & 5.89 & --- & 0.33 & 2.37 & --- & 0.64 & 0.98 & 0.049 \\
 & 0.8 & 1 & 0.03 & 1.45 & 0.94 & 0.03 & 1.14 & 0.94 & 1.00 & 1.00 & 0.051 \\
 &  & 3 & $-0.10$ & 2.60 & 0.95 & 0.29 & 1.37 & 0.96 & 0.87 & 0.97 & 0.051 \\
 &  & 5 & 0.03 & 2.84 & 0.95 & 0.10 & 1.42 & 0.94 & 0.59 & 0.95 & 0.054 \\
 &  & 9 & $-0.11$ & 2.98 & 0.95 & 0.02 & 1.27 & 0.94 & 0.22 & 0.97 & 0.051 \\
 &  & $\infty$ & $-0.16$ & 2.95 & --- & 0.08 & 1.14 & --- & 0.79 & 0.99 & 0.044 \\
\bottomrule
\end{tabular}
\end{table}

\subsection{Accuracy and speed}
\label{subsec:speed}

We compare the closed-form density \eqref{eq:pdf_closed} with the wrapping sum \eqref{eq:wrap} truncated to the windings $|k| \leq K$, as advised by \citet[Sec.~4.3.15]{Pewsey2013} and as the archived package \texttt{Wrapped} implements it with $K = 100$. We do so both at the level of density evaluation, where we take $K = 10^2$ and $K = 10^3$, and at that of maximum likelihood fitting, where we take $K = 10^2$.

The left block of Table~\ref{tab:cost} reports, over a grid of $(\nu, \rho)$ with scales matched through Lemma~\ref{lem:rho}, the modal-relative error $\|f_{\mathrm{WT}} - \tilde{f}_{\mathrm{WT}, K}\|_\infty / f_{\mathrm{WT}}(\mu)$ of the truncated sum $\tilde{f}_{\mathrm{WT}, K}$ from the closed form $f_{\mathrm{WT}}$, with $\|g\|_\infty \defin \sup_{\theta \in [0, 2\pi)} |g(\theta)|$ approximated at $5{,}000$ equispaced angles (see Remark~\ref{rem:accuracy} for the adequacy of this metric). The two densities agree to machine precision from $\nu = 9$ upwards. Below that the truncation error decays as $K^{-\nu}$: at $\nu = 3$ it is still \WTerrwrthree{} with $K = 10^2$ and would reach machine precision only near \WTKstarthree{} windings, while at the WC rung the worst cell stands at \WTerrwr{} with $K = 10^2$ and still at \WTerrwrK{} with $K = 10^3$, machine precision demanding about \WTKstarone{} windings. Truncation is not only imprecise but comparatively expensive: the wrapping sum costs a median of \WTevalwr{} times the closed form to evaluate at $K = 10^2$, and \WTevalwrK{} times at $K = 10^3$.

\begin{table}[!ht]
\caption{Accuracy and cost of the density evaluation and maximum likelihood fitting approaches, at scales matched to $\rho$. Left block: modal-relative $L^\infty$ distance from the wrapping sum \eqref{eq:wrap}, truncated to $|k| \leq K$, to the closed form \eqref{eq:pdf_closed}. Right block: median time in milliseconds of one closed-form fit, with $\nu$ fixed at the data-generating rung and with $\nu$ estimated by the odd-grid profile, $m\in\{0,1,\ldots,15,\infty\}$; and the median per-fit speed-up factors of those two approaches over their wrapping counterparts.}
\label{tab:cost}
\centering
\small
\setlength{\tabcolsep}{4pt}
\begin{tabular}{rr|rr|rrrrrrrr}
\toprule
& & \multicolumn{2}{c|}{\multirow{2}{*}{Modal-relative $L^\infty$}}
& \multicolumn{4}{c}{Time (ms), closed form}
& \multicolumn{4}{c}{Factor over wrapping} \\
\cmidrule(lr){5-8} \cmidrule(lr){9-12}
& & & & \multicolumn{2}{c}{$n$, $\nu$ fixed}
& \multicolumn{2}{c}{$n$, $\nu$ est.} & \multicolumn{2}{c}{$n$, $\nu$ fixed}
& \multicolumn{2}{c}{$n$, $\nu$ est.} \\
\cmidrule(lr){3-4} \cmidrule(lr){5-6} \cmidrule(lr){7-8}
\cmidrule(lr){9-10} \cmidrule(lr){11-12}
\multicolumn{1}{c}{$\nu$} & \multicolumn{1}{c}{$\rho$}
& \multicolumn{1}{|c}{$K=10^2$} & \multicolumn{1}{c|}{$K=10^3$}
& \multicolumn{1}{c}{50} & \multicolumn{1}{c}{500}
& \multicolumn{1}{c}{50} & \multicolumn{1}{c}{500}
& \multicolumn{1}{c}{50} & \multicolumn{1}{c}{500}
& \multicolumn{1}{c}{50} & \multicolumn{1}{c}{500} \\
\midrule
1 & 0.1 & $1.9 \cdot 10^{-3}$ & $1.9 \cdot 10^{-4}$ & 0.29 & 0.82 & 23.7 & 76.8 & 31.6 & 92.0 & 4.5 & 8.1 \\
 & 0.5 & $2.3 \cdot 10^{-4}$ & $2.3 \cdot 10^{-5}$ & 0.35 & 1.00 & 24.7 & 85.4 & 29.5 & 86.1 & 2.1 & 4.5 \\
 & 0.9 & $5.6 \cdot 10^{-6}$ & $5.6 \cdot 10^{-7}$ & 0.54 & 1.36 & 34.1 & 105.1 & 26.9 & 75.5 & 2.0 & 4.4 \\
3 & 0.1 & $8.2 \cdot 10^{-8}$ & $8.3 \cdot 10^{-11}$ & 0.34 & 0.98 & 24.1 & 80.3 & 21.7 & 73.0 & 7.2 & 8.4 \\
 & 0.5 & $3.3 \cdot 10^{-9}$ & $3.4 \cdot 10^{-12}$ & 0.38 & 1.22 & 24.7 & 87.4 & 21.3 & 70.5 & 2.3 & 3.1 \\
 & 0.9 & $3.4 \cdot 10^{-11}$ & $3.7 \cdot 10^{-14}$ & 0.56 & 1.26 & 26.8 & 89.7 & 22.1 & 71.9 & 1.6 & 2.9 \\
9 & 0.1 & $1.7 \cdot 10^{-15}$ & $1.7 \cdot 10^{-15}$ & 0.62 & 2.04 & 24.0 & 80.5 & 14.9 & 45.1 & 16.5 & 11.5 \\
 & 0.5 & $1.4 \cdot 10^{-15}$ & $1.4 \cdot 10^{-15}$ & 0.64 & 2.32 & 24.5 & 88.6 & 14.9 & 43.4 & 3.0 & 4.3 \\
 & 0.9 & $8.2 \cdot 10^{-16}$ & $8.2 \cdot 10^{-16}$ & 0.67 & 2.39 & 25.4 & 92.7 & 14.9 & 44.3 & 1.9 & 3.4 \\
21 & 0.1 & $2.9 \cdot 10^{-15}$ & $2.9 \cdot 10^{-15}$ & 1.17 & 5.06 & 23.5 & 80.4 & 7.8 & 18.2 & 16.4 & 15.5 \\
 & 0.5 & $3.2 \cdot 10^{-15}$ & $3.2 \cdot 10^{-15}$ & 1.26 & 5.99 & 24.2 & 92.6 & 7.5 & 16.8 & 10.2 & 4.7 \\
 & 0.9 & $3.0 \cdot 10^{-15}$ & $3.0 \cdot 10^{-15}$ & 1.31 & 6.06 & 25.4 & 88.8 & 7.3 & 16.5 & 15.3 & 3.9 \\
\bottomrule
\end{tabular}
\end{table}

At the fitting level, each approach was run on $M = 1{,}000$ samples per combination of $\nu$, $\rho$, and $n \in \{50, 500\}$, at $\mu = \pi$, with scales matched through Lemma~\ref{lem:rho}. All approaches share the same quasi-Newton optimiser, trigonometric-moment starting values, and tolerances. The right block of Table~\ref{tab:cost} covers two regimes. With $\nu$ fixed at the data-generating rung, the time is the median cost of fitting $(\mu, s)$ on \eqref{eq:loglik} driven by the scores \eqref{eq:score}, and the factor compares against it the same fit on the truncated wrapping likelihood with a central-difference gradient. With $\nu$ to be found from the data, the time is that of the whole odd-grid profile of Section~\ref{subsec:mle}, sixteen rungs plus the WN end, and the factor compares against it a single fit of $(\mu, s, \nu)$ with $\nu$ free and continuous on the truncated wrapping likelihood, the one a practitioner would write, started at the true $\nu$ (hence slightly benefited).

With $\nu$ fixed, the wrapping fit costs from about \WTmlefixlo{} times the closed-form one at $(\nu, n) = (21, 50)$ to about \WTmlefixhi{} times at $(1, 500)$ (medians over $\rho$). The factor grows with $n$: the wrapping cost is proportional to $nK$, whereas the closed form adds only $O(nm^2)$ to a fixed per-call overhead, so its advantage widens with the sample size; it shrinks up the ladder as $m$ enters that bound.\noclub[3]

With $\nu$ estimated, the continuous-$\nu$ fit costs a median of \WTmlewr{} times a single fixed-rung closed-form fit. More important from a practical standpoint, the profile delivers $\hat{\nu}$ and $\mathcal{V}$ for less than the cost of one continuous-$\nu$ wrapping fit in every cell of Table~\ref{tab:cost}, by a median factor of \WTmleprofwr{}. The continuous-$\nu$ fit is also much less reliable: the optimiser fails to converge in up to \WTfailwr{}\pct{} of the replicates, and $\hat{\nu}$ runs past 100 in up to \WTunscoredwr{}\pct{} of them, whereas the closed-form fits converged in every replicate. Both failures of the continuous-$\nu$ fit are worst where $\nu$ is least identifiable and recede with $n$.

The root mean squared errors of the two fixed-$\nu$ fits agree to within about \WTmleagree{} at every $\rho \geq 0.5$, and are indistinguishable from $\nu = 9$ upwards. The approaches differ only at the heavy-tailed, diffuse corner $(\nu, \rho) = (1, 0.1)$, where the discarded windings carry mass: at $n = 500$ the truncated likelihood shrinks $\hat{s}$, taking its relative bias from \WTbiasscl{} to \WTbiasswr{}. At $n = 50$ the sampling bias is larger and masks the gap.

\section{Approximating the von Mises and wrapped normal distributions}
\label{sec:vonmises}

Beyond being models in their own right, the rungs supply elementary surrogates for the two classical circular models that lack a closed-form distribution function, the vM and the WN. \citet[Sec.~5]{Pewsey2007} matched the WT distribution to the vM distribution in the $L^2$ sense over the continuous family, minimising over $(s,\nu)$. We match the mean resultant length instead to quantify the accuracy of a simple recipe for approximation. For a target with mean resultant length $\rho$, the scale of the rung $m$ is
\begin{align}
  s^*(\rho, m) \defin a^* / \sqrt{2m + 1}, \qquad e^{-a^*} P_m(a^*) = \rho,
  \label{eq:moment_match}
\end{align}
where $a^*$ is unique by Lemma~\ref{lem:rho} and obtainable by Remark~\ref{rem:fixedpoint}. For the vM distribution with concentration $\kappa$, $\rho = I_1(\kappa) / I_0(\kappa)$; for the $\mathrm{WN}(0, \sigma^2)$ distribution, $\rho = e^{-\sigma^2 / 2}$. All distances below are evaluated over 5{,}000 equispaced angles.

The rung itself remains to be chosen. For the vM distribution a best one exists: at fixed $\rho$, the $L^1$ distance of Section~\ref{subsec:sim} is U-shaped in $\nu$ (Figure~\ref{fig:vm}(c)). For each $\rho$ on the grid $0.01, 0.02, \ldots, 0.99$, write $\nu^*_{\mathrm{vM}} = 2m^*_{\mathrm{vM}} + 1$ for the minimising rung over $m = 0, 1, \ldots, 60$, and $f^*_{\mathrm{WT}}$ and $F^*_{\mathrm{WT}}$ for the density and distribution function of $\mathrm{WT}(0, s^*(\rho, m^*_{\mathrm{vM}}), \nu^*_{\mathrm{vM}})$. Figure~\ref{fig:vm}(a) displays the distance attained, against the $L^1$-optimal odd WT, the continuous-$\nu$ WT, the WN, and the WC approximants, and Table~\ref{tab:vm} lists the recommended rung and scale at $\rho = 0.1, 0.2, \ldots, 0.9$.

\begin{figure}[!ht]
\centering
\includegraphics[width=0.333\textwidth]{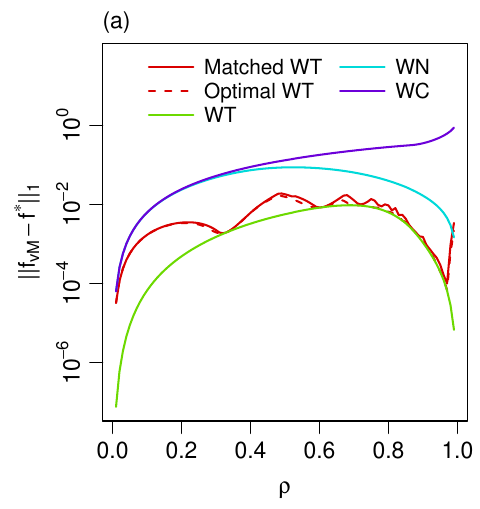}%
\includegraphics[width=0.333\textwidth]{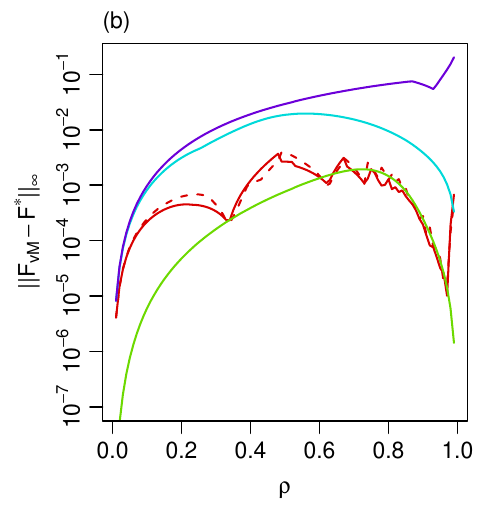}%
\includegraphics[width=0.333\textwidth]{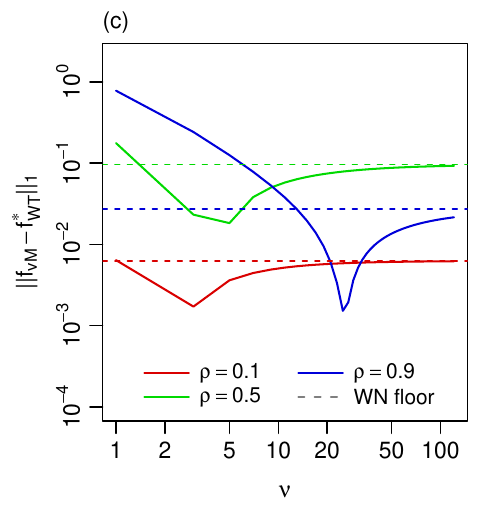}
\caption{Approximation of the vM distribution along the odd grid, on logarithmic ordinates. (a) $L^1$ distance between the vM density and the moment-matched odd WT, the $L^1$-optimal odd WT (dashed), the continuous-$\nu$ WT, and the $L^1$-optimal WN and WC approximants. (b) $L^\infty$ distance between the corresponding distribution functions. (c) $L^1$ distance against $\nu$ (logarithmic) at $\rho = 0.1, 0.5, 0.9$, with the moment-matched WN floor of each $\rho$ dashed in its colour.}
\label{fig:vm}
\end{figure}

\begin{table}[!ht]
\caption{Recommended WT approximation to the vM distribution with concentration $\kappa$: the rung $\nu^*_{\mathrm{vM}}$ minimising the $L^1$-density distance over $m \leq 60$, the scale \eqref{eq:moment_match}, and the $L^1$-density and $L^\infty$-distribution distances attained.}
\label{tab:vm}
\centering
\small
\begin{tabular}{cccccc}
\toprule
$\rho$ & $\kappa$ & $\nu^*_{\mathrm{vM}}$ & $s^*$
& $\|f_{\mathrm{vM}} - f^*_{\mathrm{WT}}\|_1$
& $\|F_{\mathrm{vM}} - F^*_{\mathrm{WT}}\|_\infty$ \\
\midrule
0.1 & 0.201 & 3 & 2.2457 & $1.7 \cdot 10^{-3}$ & $2.2 \cdot 10^{-4}$ \\
0.2 & 0.408 & 3 & 1.7288 & $3.5 \cdot 10^{-3}$ & $4.5 \cdot 10^{-4}$ \\
0.3 & 0.629 & 3 & 1.4083 & $2.3 \cdot 10^{-3}$ & $3.4 \cdot 10^{-4}$ \\
0.4 & 0.873 & 3 & 1.1676 & $6.2 \cdot 10^{-3}$ & $1.2 \cdot 10^{-3}$ \\
0.5 & 1.151 & 5 & 1.0421 & $1.8 \cdot 10^{-2}$ & $2.7 \cdot 10^{-3}$ \\
0.6 & 1.509 & 5 & 0.8721 & $8.5 \cdot 10^{-3}$ & $1.4 \cdot 10^{-3}$ \\
0.7 & 2.006 & 7 & 0.7474 & $1.3 \cdot 10^{-2}$ & $1.7 \cdot 10^{-3}$ \\
0.8 & 2.862 & 11 & 0.6134 & $9.5 \cdot 10^{-3}$ & $1.3 \cdot 10^{-3}$ \\
0.9 & 5.291 & 25 & 0.4414 & $1.5 \cdot 10^{-3}$ & $1.9 \cdot 10^{-4}$ \\
\bottomrule
\end{tabular}
\end{table}

Neither the moment matching nor the odd grid costs much in performance loss over optimising $(s,\nu)$. The $L^1$-optimal odd WT only lowers the $L^1$ distance by a factor of at most \WTvmprice{} and moves the selected rung by at most one; it does not improve the distribution function, which the moment-matched rung approximates at least as well at \WTvmsupFbetter{} of the 99 concentrations, since matching $\rho$ fixes the leading Fourier coefficient of the distribution function. The $L^1$ distance of the moment-matched rung exceeds the one attained over the continuous family by a factor of at most about \WTvmfactor{} for $0.3 \leq \rho \leq 0.95$, while both WT variants are closer to the vM density than the best WN and WC approximants at almost every $\rho$, the odd grid by median factors of 6 and 16, respectively. Only at the top of the grid, where the continuous optimum climbs past the last rung searched, $\nu = 121$ ($\nu \approx 300$ at $\rho = 0.99$), do the odd WT errors spike, an artefact of that ceiling (the $L^1$ error there is \WTvmceilLone{}). The supremum distance $\|F_{\mathrm{vM}} - F^*_{\mathrm{WT}}\|_\infty$ is at most \WTvmsupF{}, attained at $\rho = \WTvmsupFrho{}$ (Figure~\ref{fig:vm}(b)), so the closed form \eqref{eq:cdf_closed} gives an equally elementary approximation to the vM distribution function.\nowidow[3]

For the WN distribution no rung is best, since it is the limit as $\nu \to \infty$ of the family and the distance decreases throughout. Figure~\ref{fig:wn}(a) reports the $L^1$ distance between the $\mathrm{WN}(0, \sigma^2)$ density and the matched rung against $\nu$. It decays empirically like $\nu^{-1}$, with $\nu \times L^1$ between about $0.4$ and $1$ for $\sigma \leq 1$, and is smaller by more than an order of magnitude at $\sigma = 2$, the high-dispersion regime where the wrapping sum for the WN density converges most slowly. Concretely, the rung $\nu = 21$ keeps the $L^1$ distance below \WTwnLtwentyone{} at every $\sigma$ considered, and $\nu = 5$ already attains \WTwnLfivesigtwo{} at $\sigma = 2$; the supremum distance between the two distribution functions is smaller still, at most about \WTwnKtwentyone{} for $\nu = 21$ (Figure~\ref{fig:wn}(b)). Table~\ref{tab:wn} lists, for each $\rho$, the smallest rung $\nu^*_{\mathrm{WN}}$ whose $L^1$ distance is at most $0.1$, together with its scale and the two distances.

\begin{table}[!ht]
\caption{Recommended WT approximation to the $\mathrm{WN}(0, \sigma^2)$ distribution with scale $\sigma$: the smallest rung $\nu^*_{\mathrm{WN}}$ whose $L^1$ distance to the WN density is at most $0.1$, the scale \eqref{eq:moment_match}, and the $L^1$-density and $L^\infty$-distribution distances attained.}
\label{tab:wn}
\centering
\small
\begin{tabular}{cccccc}
\toprule
$\rho$ & $\sigma$ & $\nu^*_{\mathrm{WN}}$ & $s^*$
& $\|f_{\mathrm{WN}} - f^*_{\mathrm{WT}}\|_1$
& $\|F_{\mathrm{WN}} - F^*_{\mathrm{WT}}\|_\infty$ \\
\midrule
0.1 & 2.146 & 1 & 2.3026 & $1.3 \cdot 10^{-2}$ & $1.7 \cdot 10^{-3}$ \\
0.2 & 1.794 & 1 & 1.6094 & $4.9 \cdot 10^{-2}$ & $6.8 \cdot 10^{-3}$ \\
0.3 & 1.552 & 3 & 1.4083 & $4.7 \cdot 10^{-2}$ & $6.3 \cdot 10^{-3}$ \\
0.4 & 1.354 & 3 & 1.1676 & $8.1 \cdot 10^{-2}$ & $1.1 \cdot 10^{-2}$ \\
0.5 & 1.177 & 5 & 1.0421 & $7.8 \cdot 10^{-2}$ & $1.1 \cdot 10^{-2}$ \\
0.6 & 1.011 & 7 & 0.9088 & $7.4 \cdot 10^{-2}$ & $1.1 \cdot 10^{-2}$ \\
0.7 & 0.845 & 7 & 0.7474 & $8.5 \cdot 10^{-2}$ & $1.5 \cdot 10^{-2}$ \\
0.8 & 0.668 & 7 & 0.5822 & $9.5 \cdot 10^{-2}$ & $1.8 \cdot 10^{-2}$ \\
0.9 & 0.459 & 9 & 0.4089 & $8.0 \cdot 10^{-2}$ & $1.6 \cdot 10^{-2}$ \\
\bottomrule
\end{tabular}
\end{table}

The WT surrogate is a genuine density by construction, with a closed-form distribution function. Accurate evaluation of the WN density is a solved problem \citep[Sec.~III.C]{Kurz2014a}, but a fixed Fourier truncation is not a density when concentrated: at $\sigma = 0.3$ the $K = 3$ truncation dips well below zero over a wide arc away from the mode, and $K = 8$ still crosses zero there (Figure~\ref{fig:wn}(c)). At every $\sigma$, the $\nu = 21$ rung is a single rational expression, with no switching rule and no truncation order to tune, and it is smooth in its parameters, free of the kinks that the switch introduces.

\begin{figure}[!ht]
\centering
\includegraphics[width=0.333\textwidth]{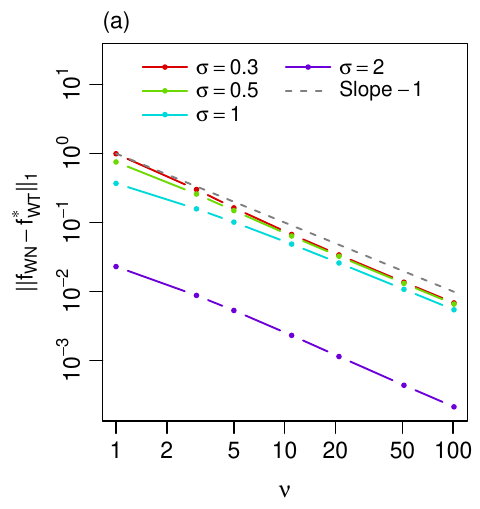}%
\includegraphics[width=0.333\textwidth]{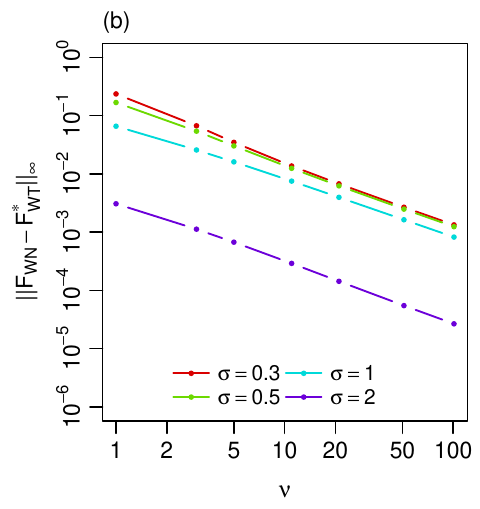}%
\includegraphics[width=0.333\textwidth]{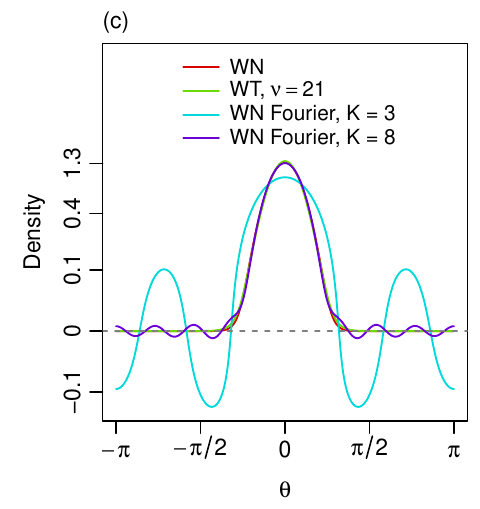}
\caption{Approximation of the WN distribution along the odd grid. (a) $L^1$ distance between the $\mathrm{WN}(0, \sigma^2)$ density, $\sigma \in \{0.3, 0.5, 1, 2\}$, and the matched rung against $\nu$, on logarithmic scales; the dashed line has slope $-1$. (b) Supremum distance between the corresponding distribution functions, on the same scales. (c) Densities at $\sigma = 0.3$: exact WN, matched WT with $\nu = 21$, and WN Fourier series truncated after $K = 3$ and $K = 8$ terms, on a pseudo-logarithmic ordinate.}
\label{fig:wn}
\end{figure}

\section{Orientations of termite mounds}
\label{sec:application}

The orientations of the mounds of the termite \emph{Amitermes laurensis} recorded by \citet{Spain1983} at 14 sites in northern Queensland, which form data set B.13 of \citet{Fisher1993} and are available as \texttt{fisherB13} in the R package \texttt{circular} \citep{Agostinelli2025}, are axes rather than directions: each raw angle is the orientation of the longest axis of the mound base, recorded to $1^\circ$ clockwise from geographic north. The rounding was smoothed by perturbing each angle with an independent uniform on $(-0.5^\circ, 0.5^\circ)$, and the perturbed angles were doubled, $\theta \mapsto 2\theta \bmod 2\pi$, as is standard for axial data. On the doubled scale $\theta = 0$ is the north-south axis and $\theta = \pi$ the east-west one. The sites differ in sample size, in angular concentration, and, as it turns out, in tail weight.

Maximum likelihood fits were computed at every site over the rungs $m = 0, 1, \ldots, 30,\infty$, together with the vM fit. Goodness of fit was assessed with the bootstrap PAD test of Section~\ref{sec:cdf} at $\hat{\nu}$, under the WN fit when $\hat{\nu} = \infty$, with $B = 999$ bootstrap replicates, so the $p$-values are conditional on $\hat{\nu}$.

Table~\ref{tab:sites} collects the results. A finite rung $\hat{\nu} \geq 3$ is selected at \WTsitesinterior{} of the 14 sites, most often $\hat{\nu} = 5$, at \WTsitesfive{} of them, while site 12 selects the WC distribution, $\hat{\nu} = 1$, and \WTsiteswn{} sites select the WN end, $\hat{\nu} = \infty$. The AIC favours an odd WT with $\nu \geq 3$ at six sites, the WC at one, the WN at four, and the vM at the remaining three. The PAD test rejects at none of the sites at the 5\pct{} significance level, the smallest $p$-value being \WTgofmin{}.

Figure~\ref{fig:data} illustrates three representative sites: site 13, the largest with $n = 132$, is the clearest instance of an interior rung, its profile set $[3, 15]$ excluding both ends of the ladder; site 12 illustrates the WC end and site 6 the WN end. The probability integral transform values at site 13, shown in Figure~\ref{fig:data}(d), display no systematic departure from the diagonal ($p\text{-value} = 0.202$).

\begin{table}[!ht]
\caption{Maximum likelihood fits to the termite-mound orientations at the 14 sites, indicating their sample sizes $n$ and sample mean resultant lengths $\bar{R}$. The log-likelihood $\hat{\ell}_{\mathrm{WT}}(\hat\nu)$ refers to the selected $\hat{\nu}$, with profile set $\mathcal{V}$, and is that of the WN fit at $\hat{\nu} = \infty$, while $\Delta_{\mathrm{WC}}$, $\Delta_{\mathrm{WN}}$, and $\Delta_{\mathrm{vM}}$ are the differences between $\hat{\ell}_{\mathrm{WT}}(\hat{\nu})$ and the maximum log-likelihoods of the WC, WN, and vM fits. The AIC column gives the model with the lowest AIC. The last column is the parametric-bootstrap $p$-value of the PAD test.}
\label{tab:sites}
\centering
\small
\setlength{\tabcolsep}{4pt}
\begin{tabular}{rrrrrrrrrrr}
\toprule
Site & $n$ & $\bar{R}$ & $\hat{\nu}$ & $\mathcal{V}$
& $\hat{\ell}_{\mathrm{WT}}(\hat{\nu})$
& $\Delta_{\mathrm{WC}}$ & $\Delta_{\mathrm{WN}}$ & $\Delta_{\mathrm{vM}}$
& AIC & PAD \\
\midrule
1 & 100 & 0.721 & $5$ & $[3, 43]$ & $-121.89$ & 5.57 & 2.79 & $-0.14$ & vM & 0.410 \\
2 & 50 & 0.849 & $19$ & $[3, \infty]$ & $-43.12$ & 7.24 & 0.12 & 0.02 & vM & 0.472 \\
3 & 50 & 0.887 & $\infty$ & $[5, \infty]$ & $-35.03$ & 8.63 & 0.00 & 0.19 & WN & 0.880 \\
4 & 50 & 0.887 & $\infty$ & $[5, \infty]$ & $-35.19$ & 9.03 & 0.00 & 0.22 & WN & 0.570 \\
5 & 50 & 0.871 & $5$ & $[3, \infty]$ & $-38.39$ & 4.00 & 0.82 & 0.44 & vM & 0.493 \\
6 & 50 & 0.923 & $\infty$ & $[3, \infty]$ & $-25.04$ & 7.55 & 0.00 & 0.05 & WN & 0.912 \\
7 & 66 & 0.847 & $3$ & $[3, 13]$ & $-55.68$ & 4.51 & 4.32 & 1.74 & WT & 0.411 \\
8 & 48 & 0.812 & $3$ & $[1, 9]$ & $-45.41$ & 1.62 & 5.71 & 1.91 & WT & 0.055 \\
9 & 100 & 0.843 & $\infty$ & $[7, \infty]$ & $-87.89$ & 15.46 & 0.00 & 0.66 & WN & 0.743 \\
10 & 50 & 0.951 & $5$ & $[3, \infty]$ & $-12.24$ & 4.16 & 1.55 & 1.25 & WT & 0.629 \\
11 & 37 & 0.944 & $5$ & $[3, \infty]$ & $-11.02$ & 3.27 & 1.77 & 1.43 & WT & 0.577 \\
12 & 31 & 0.857 & $1$ & $[1, 3]$ & $-19.59$ & 0.00 & 7.97 & 6.24 & WC & 0.477 \\
13 & 132 & 0.924 & $5$ & $[3, 15]$ & $-62.70$ & 10.42 & 6.11 & 3.16 & WT & 0.202 \\
14 & 92 & 0.906 & $5$ & $[3, \infty]$ & $-54.91$ & 7.81 & 2.02 & 1.04 & WT & 0.309 \\
\bottomrule
\end{tabular}
\end{table}

\begin{figure}[!ht]
\centering
\includegraphics[width=0.25\textwidth]{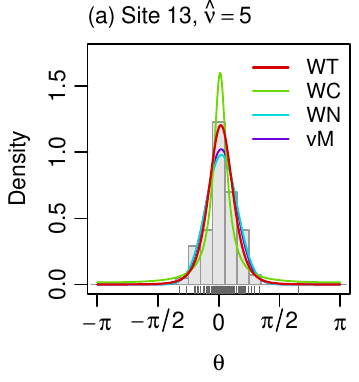}%
\includegraphics[width=0.25\textwidth]{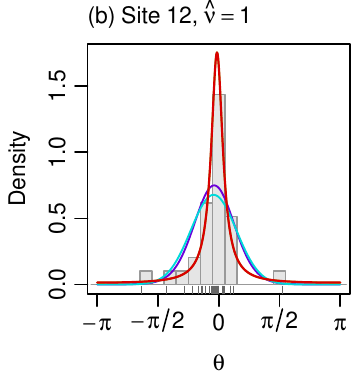}%
\includegraphics[width=0.25\textwidth]{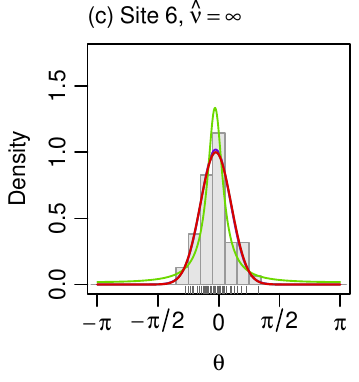}%
\includegraphics[width=0.25\textwidth]{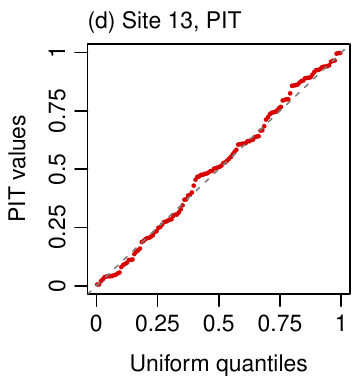}
\caption{Termite mound orientations at three representative sites, with the fitted WT, WC, WN, and vM densities superimposed on the histogram: (a) site 13, $\hat{\nu} = 5$; (b) site 12, $\hat{\nu} = 1$; (c) site 6, $\hat{\nu} = \infty$. (d) Probability-probability plot of the site-13 probability integral transform values against uniform quantiles (dashed diagonal).}
\label{fig:data}
\end{figure}

The selected rungs cluster the sites into three groups by tail weight: site 12, whose few mounds far from the prevailing axis pull it to the WC end; sites 1, 5, 7, 8, 10, 11, 13, and 14, which select the intermediate rungs $\hat{\nu} = 3$ or $5$; and sites 3, 4, 6, and 9, whose tight symmetric clustering places them at the WN end, joined there in practice by site 2, whose $\hat{\nu} = 19$ comes with a profile set open to $\infty$.

\section{Discussion}
\label{sec:discussion}

The tractability established for the wrapped $t$ distribution is specific to odd degrees of freedom: only then is the order of $K_{\nu/2}$ in \eqref{eq:cf_bessel} a half-integer, and only then do the Fourier coefficients \eqref{eq:cf_odd} reduce to a polynomial times a geometric sequence. In practice the restriction is mild, since the likelihood is typically flat in $\nu$ (Section~\ref{sec:inference}) and little is lost by moving along the odd grid.

The closed forms are also robust to the standard device for introducing asymmetry: sine-skewing \citep{Umbach2009, Abe2011a} multiplies a symmetric circular density by $1 + \lambda \sin(\theta - \mu)$ with $|\lambda| \leq 1$, and both the density and the distribution function of the skewed law remain elementary, because $\int_0^\theta f_{\mathrm{WT}}(\vartheta; \mu, s, \nu) \sin(\vartheta - \mu)\, \rd \vartheta$ is, by \eqref{eq:pdf_closed} and the substitution $v = \cos(\vartheta - \mu)$, the integral of a rational function of $v$.

Beyond distribution theory, the closed-form $\theta$-score (Proposition~\ref{prop:score}) and distribution function make it straightforward to place the odd WT distribution as the stationary law of a circular diffusion. Two constructions are available: a constant-volatility circular Langevin diffusion whose drift is proportional to the $\theta$-score, interpolating with $\nu$ between the WC and WN Langevin diffusions \citep[Sec.~2.1]{Garcia-Portugues2019}; and a diffusion obtained by transforming the Wiener process, which yields exact likelihood inference \citep{Garcia-Portugues:exactdiff}.

Multivariate analogues are a natural next step. On the torus, wrapping a multivariate Student's $t$ variable with odd degrees of freedom yields marginals within the present family, but we have found no closed form for the multivariate analogue of the Poisson-kernel summation; the bivariate WC distribution of \citet{Kato2015a} suggests that useful toroidal members are to be sought through conditional constructions instead.

\section*{Supplementary materials}

The GitHub repository \url{https://github.com/egarpor/oddwrappedt} contains the code that implements the closed forms and regenerates all the figures, tables, and numerical values in the paper. The timings in Section~\ref{subsec:speed} correspond to a single core of an Apple M4 Pro. The termite mound orientations of Section~\ref{sec:application} are available as \texttt{fisherB13} in the R package \texttt{circular}.

\section*{Acknowledgments}

The first author acknowledges financial support from grant PID2024-158399NB-I00, funded by MICIU/AEI/10.13039/501100011033 and ERDF/EU. The second author acknowledges financial support from JSPS KAKENHI Grant Number JP25K15037.

\section*{Declaration of the use of generative AI}

During the preparation of this work the authors used Claude Code (Anthropic) in order to prototype the numerical experiments and the data analysis, and to revise the manuscript. After using this tool the authors reviewed and edited the content as necessary and take full responsibility for the content of the publication.

\appendix

\section{Proofs}
\label{app:proofs}

\begin{proof}[Proof of Proposition~\ref{prop:pdf}]
Since $\sum_{k \in \Z} |k|^j r^{|k|} < \infty$ for every $j \geq 0$ and $r \in (0, 1)$, the exchange of the two summations in \eqref{eq:fourier} is licit, and $\sum_{k \in \Z} r^{|k|} e^{-\im k u}$, a power series in $r$ with unit radius of convergence, may be differentiated termwise, giving $\mathcal{L}_r^j \mathcal{P}_r(u) = \sum_{k \in \Z} |k|^j r^{|k|} e^{-\im k u}$. Substituting into \eqref{eq:fourier} yields~\eqref{eq:pdf_closed}.
\end{proof}

\begin{proof}[Proof of Proposition~\ref{prop:eulerian}]
The identities $r^k \cos(k u) = \Real\, z^k$ and $r^k \sin(k u) = -\Imag\, z^k$, valid for $z = r e^{-\im u}$, turn the Poisson kernel \eqref{eq:poisson} into $\mathcal{P}_r(u) = 1 + 2\sum_{k \geq 1} r^k \cos(ku) = 1 + 2\,\Real \sum_{k \geq 1} z^k$, which gives the $j = 0$ identity after summing the geometric series. Termwise application of $\mathcal{L}_r$, together with $\mathcal{L}_r r^k = k r^k$, gives $\mathcal{L}_r^j \mathcal{P}_r(u) = 2\,\Real \sum_{k \geq 1} k^j z^k$ for $j \geq 1$, and the generating identity of the Eulerian polynomials yields the first identity in \eqref{eq:eulerian}. Likewise, since $\mathcal{L}_r^j (r^k / k) = k^{j-1} r^k$, the Fourier series in \eqref{eq:antider}, derived in Section~\ref{sec:cdf} from the Fourier series of $\mathcal{P}_r$ alone, gives $\mathcal{L}_r^j \mathcal{Q}_r(u) = 2 \sum_{k \geq 1} k^{j-1} r^k \sin(k u) = -2\,\Imag \sum_{k \geq 1} k^{j-1} z^k$ for $j \geq 1$, which is the second identity in \eqref{eq:eulerian}, whereas the case $j = 0$ follows from $\sum_{k \geq 1} z^k / k = -\log(1 - z)$.
\end{proof}

\begin{proof}[Proof of Corollary~\ref{cor:rational}]
Here and in the remaining proofs, $D$ abbreviates $D(u)$. Start from $N_0 = 1 - r^2$, given by \eqref{eq:poisson}, and $T_1 = 2r$, given by \eqref{eq:LA}. Applying $\mathcal{L}_r$ to these quotients at fixed $u$, with $\mathcal{L}_r D = 2r(r - \cos u)$, shows that the numerators obey the recursions
\begin{align}
  N_{j+1} = D\, \mathcal{L}_r N_j - (j + 1) (\mathcal{L}_r D)\, N_j, \qquad
  T_{j+1} = D\, \mathcal{L}_r T_j - j (\mathcal{L}_r D)\, T_j,
  \label{eq:recursions}
\end{align}
for $j \geq 0$ and $j \geq 1$, respectively. The operator $\mathcal{L}_r$ does not raise the degree in $\cos u$, whereas $D$ and $\mathcal{L}_r D$ have degree one, so induction on $j$ in \eqref{eq:recursions} shows that $N_j$ and $T_j$ are polynomials in $\cos u$ of degrees at most $j$ and $j - 1$, respectively. Substituting these quotients into \eqref{eq:pdf_closed} gives the last~claim.
\end{proof}

\begin{proof}[Proof of Corollary~\ref{cor:expansion}]
By Corollary~\ref{cor:rational}, $\mathcal{L}_r^j \mathcal{P}_r(u) = N_j(\cos u, r) / D^{j+1}$ with $N_j$ of degree at most $j$ in $\cos u$. Since $2 r \cos u = 1 + r^2 - D$, each $N_j$ is also a polynomial of degree at most $j$ in $D$, say $N_j = \sum_{i=0}^j \tau_{j,i}(r)\, D^i$. Substituting into \eqref{eq:pdf_closed} and collecting powers of $D$ gives
\begin{align*}
  2\pi f_{\mathrm{WT}}(\theta; \mu, s, \nu) = \sum_{k=1}^{m+1} v_k\,
  D^{-k}, \qquad
  v_k = \sum_{j = k-1}^m b_{m,j}\, a^j\, \tau_{j, j+1-k}.
\end{align*}
The normalising constants \eqref{eq:cn} follow by setting $\zeta \defin (1 + r^2) / (1 - r^2)$, so that $\sqrt{\zeta^2 - 1} = 2r / (1 - r^2)$ and $D = (1 - r^2)\{\zeta - \sqrt{\zeta^2 - 1}\cos u\}$. Since $\zeta / \sqrt{\zeta^2 - 1} = (1 + r^2) / (2r)$, $D^{-k} \propto \{\cosh(\kappa / k) - \sinh(\kappa / k) \cos u\}^{-k}$ for the $\kappa$ solving $\coth(\kappa / k) = (1 + r^2) / (2r)$, which identifies $g_k$ as the \citet{Jones2005} density with $\psi = -1/k$. Moreover,
\begin{align*}
  \int_0^{2\pi} D^{-k}\, \rd u
  = \frac{1}{(1 - r^2)^{k}} \int_{-\pi}^{\pi}
  \frac{\rd x}{\{\zeta - \sqrt{\zeta^2 - 1}\cos x\}^{k}}
  = \frac{2\pi\, \mathrm{Le}_{k-1}(\zeta)}{(1 - r^2)^{k}}, \qquad
  k \geq 1,
\end{align*}
by the approach that normalises the $\psi < 0$ members of \citet[Sec.~2.2]{Jones2005}: the integral is, by Laplace's integral, $2\pi$ times the Legendre function $\mathrm{Le}_{-k}$ of the first kind and degree $-k$, which the reflection identity $\mathrm{Le}_{-\lambda - 1} = \mathrm{Le}_{\lambda}$ \citep[Eq.~14.9.11]{NIST:DLMF} at $\lambda = k - 1$ turns into the Legendre polynomial $\mathrm{Le}_{k-1}$ of degree $k - 1$. The finite sum in \eqref{eq:cn} is then the explicit form of the Jacobi polynomials \citep[Eq.~18.5.8 with $\alpha = \beta = 0$]{NIST:DLMF}, $\mathrm{Le}_{k-1} = P_{k-1}^{(0,0)}$ \citep[Eq.~18.7.9]{NIST:DLMF},
\begin{align*}
  \mathrm{Le}_{k-1}(\zeta) = \sum_{i=0}^{k-1} \binom{k-1}{i}^2
  \left(\frac{\zeta - 1}{2}\right)^{i}
  \left(\frac{\zeta + 1}{2}\right)^{k-1-i},
\end{align*}
where the symmetry $\binom{k-1}{k-1-i} = \binom{k-1}{i}$ has been used; evaluating at $(\zeta - 1)/2 = r^2 / (1 - r^2)$ and $(\zeta + 1)/2 = 1 / (1 - r^2)$ gives \eqref{eq:cn}. Therefore \eqref{eq:expansion} holds with $w_k = v_k c_k / (2\pi)$, and $\sum_{k=1}^{m+1} w_k = 1$ because both sides of \eqref{eq:expansion} integrate to one.

It remains to identify $w_1 = v_1 / (1 - r^2)$, which involves only the leading coefficients $\tau_j = \tau_{j,j}$. Since $\mathcal{L}_r D = 2r(r - \cos u) = D - (1 - r^2)$, in the coordinates $(r, D)$ at fixed $u$ the operator reads $\mathcal{L}_r = r \partial_r + \{D - (1 - r^2)\}\partial_D$; extracting the coefficient of $D^{j+1}$ in the recursion for $N_{j+1}$ in \eqref{eq:recursions} gives $\tau_{j+1} = r \tau_j' + j \tau_j - (j + 1)\tau_j = r\tau_j' - \tau_j$, and $\tau_0 = 1 - r^2$, whence $\tau_j = (-1)^j - r^2$ for every $j \geq 0$ by induction. Consequently,
\begin{align*}
  v_1 = \sum_{j=0}^m b_{m,j}\, a^j \left\{(-1)^j - r^2\right\}
  = P_m(-a) - r^2 P_m(a),
\end{align*}
which gives the first expression in \eqref{eq:w1} upon dividing by $1 - r^2 = 1 - e^{-2a}$. For the second expression, write $\Sigma_m(z) \defin \sum_{i=0}^m (m+i)! / \{i!\, (m-i)!\, (2z)^i\}$, so that $\Sigma_m(z) = P_m(z) / (b_{m,m} z^m)$ by \eqref{eq:Pm}. The half-integer expansion of $I_{m+1/2}$ \citep[Eqs.~10.47.7 and 10.49.8]{NIST:DLMF} reads $\sqrt{\pi / (2z)}\, I_{m+1/2}(z) = (2z)^{-1} \{e^{z} \Sigma_m(-z) + (-1)^{m+1} e^{-z} \Sigma_m(z)\}$, and $\Sigma_m(-a) = (-1)^m P_m(-a) / (b_{m,m} a^m)$ turns it into $P_m(-a) - e^{-2a} P_m(a) = (-1)^m b_{m,m}\, a^{m+1} e^{-a} \sqrt{2\pi / a}\, I_{m+1/2}(a)$. Since $I_{m+1/2}(a) > 0$ for $a > 0$, the sign of $w_1$ is $(-1)^m$.
\end{proof}

\begin{proof}[Proof of Proposition~\ref{prop:cdf}]
Substituting $u = \vartheta - \mu$ and integrating \eqref{eq:pdf_closed} termwise over $u \in [-\mu, \theta - \mu]$, each term integrates to $\mathcal{L}_r^j \mathcal{Q}_r(\theta - \mu) - \mathcal{L}_r^j \mathcal{Q}_r(-\mu)$, since $\mathcal{L}_r^j \mathcal{Q}_r$ is an antiderivative in $u$ of $\mathcal{L}_r^j \mathcal{P}_r$: $\mathcal{Q}_r$ is one of $\mathcal{P}_r$ by definition, and $\mathcal{L}_r$ acts only on $r$ and commutes with $\partial_u$, $\mathcal{Q}_r$ being smooth in $(r, u)$.
\end{proof}

\begin{proof}[Proof of Lemma~\ref{lem:rho}]
Differentiation gives $\rd \{e^{-a} P_m(a)\} / \rd a = e^{-a}\{P_m'(a) - P_m(a)\}$, while the coefficients \eqref{eq:Pm} satisfy $j b_{m,j} / b_{m,j-1} = 2(m - j + 1) / (2m - j + 1) \leq 1$ for $j = 1, \ldots, m$, with equality only at $j = 1$. Collecting equal powers of $a$ therefore yields
\begin{align*}
  P_m'(a) - P_m(a) = -\sum_{j=2}^m (b_{m,j-1} - j b_{m,j})\, a^{j-1}
  - b_{m,m}\, a^m < 0, \qquad a > 0,
\end{align*}
since every summand is non-negative and $b_{m,m} > 0$. The limits follow from $P_m(0) = 1$ and from the exponential factor dominating the polynomial growth of $P_m$.
\end{proof}

\begin{proof}[Proof of Proposition~\ref{prop:score}]
The differentiated series $\sum_{k \geq 1} k^{j+1} r^k$ converges for $r \in (0, 1)$, so the Fourier series in the proof of Proposition~\ref{prop:eulerian} may be differentiated termwise, giving, for $j \geq 0$,
\begin{align*}
  \partial_u \mathcal{L}_r^j \mathcal{P}_r(u)
  &= -2\sum_{k \geq 1} k^{j+1} r^k \sin(ku)
  = -\mathcal{L}_r^{j+2} \mathcal{Q}_r(u), \\
  \partial_a \mathcal{L}_r^j \mathcal{P}_r(u)
  &= -2\sum_{k \geq 1} k^{j+1} r^k \cos(ku)
  = -\mathcal{L}_r^{j+1} \mathcal{P}_r(u),
\end{align*}
using $\partial_a r^k = -k r^k$ for $r = e^{-a}$. Since $\theta$ and $\mu$ enter \eqref{eq:pdf_closed} only through $u = \theta - \mu$, $\partial_\mu = -\partial_u = -\partial_\theta$, and the first identity yields the $\mu$- and $\theta$-scores after dividing by the density. For the scale, $a = \sqrt{\nu} s$ gives $\partial / \partial \log s = a\, \partial/\partial a$, which acts on the coefficients $b_{m,j}\, a^j$, multiplying the $j$th term by $j$, and on $\mathcal{L}_r^j \mathcal{P}_r$ through $r$, contributing $-a\, \mathcal{L}_r^{j+1} \mathcal{P}_r$ by the second identity; collecting terms and dividing by the density gives the $\log s$-score.
\end{proof}

\begin{proof}[Proof of Corollary~\ref{cor:fisher}]
Substituting $u = \theta - \mu$ in $\boldsymbol{\mathcal{I}}(s) = \int_0^{2\pi} \boldsymbol{U}(\theta) \boldsymbol{U}(\theta)^\top f_{\mathrm{WT}}(\theta; \mu, s, \nu)\, \allowbreak \rd \theta$, and using that the integrand is $2\pi$-periodic in $u$, gives an integral over $u \in [-\pi, \pi]$ free of $\mu$. The $\mu$-score is an odd function of $u$, as each $\mathcal{L}_r^{j+2} \mathcal{Q}_r$ is $\sin u$ times a polynomial in $\cos u$ over a power of $D$ by Corollary~\ref{cor:rational}, whereas the $\log s$-score and the density are even; the off-diagonal integrand is therefore odd and integrates to zero over $[-\pi, \pi]$.
\end{proof}


\fi

\end{document}